# A fully autonomous ellipsometry AI scientist capable of scientific decision-making

Ren Iwayama[1,†], Yuki Ikarashi[1,†], Naoki Kurokawa[1], James N. Hilfiker[2], Takuya Matsui[3], Hitoshi Sai[3], Takumi Oka[1], Takashi Koida[4], Manuela Schiek[5], Akihiro Baba[1], Sota Kikuchi[1], Kosei Kushida[1], Issei Watanabe[1], Shunsuke Banno[1], Tomoya Ohashi[1], Jiro Nishinaga[6], Jyunya Takashima[7], Takuji Maekawa[8], Hitoshi Tampo[4], Takayuki Nagai[9], Kota Hanzawa[10], Hidenori Hiramatsu[9,10], Hideo Hosono[9,11] & Hiroyuki Fujiwara[1,*]

[1]*Department of Electrical, Electronic and Computer Engineering, Gifu University, 1-1 Yanagido, Gifu, 501-1193, Japan*

[2]*J.A. Woollam Co., Inc., 311 South 7th Street, Lincoln, Nebraska, 68508, USA*

[3]*Renewable Energy Advanced Research Center, National Institute of Advanced Industrial Science and Technology (AIST), Central2, 1-1-1 Umezono, Tsukuba, Ibaraki, 305-8568, Japan*

[4]*Research Institute for Energy Efficient Technologies, National Institute of Advanced Industrial Science and Technology (AIST), Central2, 1-1-1 Umezono, Tsukuba, Ibaraki, 305-8568, Japan*

[5]*Center for Surface- and Nanoanalytics (ZONA), Institute for Physical Chemistry (IPC) & Linz Institute for Organic Solar Cells (LIOS), Johannes Kepler University, Altenberger Str. 69, 4040 Linz, Austria*

[6]*Department of Electrical Engineering and Bioscience, Waseda University, 3-4-1, Okubo, Shinjuku-ku, Tokyo 169-8555, Japan*

[7]*J.A. Woollam Japan Co., Inc., Fujibuilding 2F, 5-22-9 Ogikubo, Suginami-ku, Tokyo, 167-0051, Japan*

[8]*Rohm Research and Development Center, ROHM Co., Ltd., 21, Saiin Mizosaki-cho, Ukyo-ku, Kyoto, 615-8585, Japan*

[9]*MDX Research Center for Element Strategy, Institute of Integrated Research, Institute of Science Tokyo, 4259 Nagatsuta, Midori, Yokohama 226-8501, Japan*

[10]*Materials and Structures Laboratory, Institute of Integrated Research, Institute of Science Tokyo, 4259 Nagatsuta, Midori, Yokohama 226-8501, Japan*

[11]*Department of Physics, Korea University, Anam-dong 5, Seongbuk-gu, Seoul 02841, Republic of Korea*

† These authors contributed equally: Ren Iwayama, Yuki Ikarashi

*Corresponding author: fujiwara.hiroyuki.u7@f.gifu-u.ac.jp

# Abstract (149 words)

One of the hardest inverse problems in experimental science arises in spectroscopic ellipsometry, where analysis relies on time-consuming nonlinear regression guided by expert experience. Here we report a fully autonomous, closed-loop AI scientist that solves this inverse problem using an experience database to optimize measurement conditions, optical models and inversion tools, guided by a four-dimensional oracle in digital-twin space. The oracle evaluates every option against ground truth, rarely available experimentally. A 186-dimensional vector derived from sample analysis retrieves analogous twins, from which a large language model (LLM) makes scientific decisions. Powered by one million twins with over 100 million oracle verdicts and a state-of-the-art LLM, the AI scientist achieved expert-level pass rates on 118 real samples without prior information, halving analysis time and outperforming less experienced human analysts. The ability to solve a forward problem can thus be transformed, through large-scale experience, into the ability to solve its inverse.

Supplementary Video 1: https://www.youtube.com/watch?v=4ZsXEmjBqnc

# Main (3497 words)

Much of experimental science proceeds in reverse: physical properties are inferred from their measurable consequences, as in the determination of crystal structures from diffraction patterns[1]. Yet the difficulty of such inverse problems extends far beyond numerical inversion. Scientists must decide what to measure, which physical models to adopt and when to trust the result—interdependent decisions that the data alone cannot settle[2]. These decisions rely on scientific judgement[3], acquired through years of experimental practice. The defining challenge for an autonomous AI scientist is therefore not merely to automate numerical inversion, but to acquire scientific judgement itself.

AI scientists based on large language models (LLMs) have begun to demonstrate autonomous scientific decision-making in computational research[4]. In experimental science, however, existing autonomous agents largely rely on human expertise encoded in instructions[5,6], whereas autonomous inverse analyses are assessed primarily by agreement with experimental data[7]. Neither approach provides a reliable basis for acquiring scientific judgement: instructions convey only what experts can articulate, and agreement with data can be reached by an incorrect model. What is missing is a source of experience in which the consequences of scientific decisions can be evaluated against ground truth.

Spectroscopic ellipsometry, a widely used technique for optical characterization[8], exemplifies the difficulty of inverse problems in a particularly demanding form. Although the forward problem (i.e., calculating ellipsometry spectra from a known sample structure and optical constants) is straightforward, inversion requires approximating the real sample using optical and dielectric function models and adjusting their parameters to fit experimental spectra[8]. Even physically implausible parameter values can often provide a reasonable fit[9], so fitting error alone cannot establish physical correctness. Consequently, the extracted material properties often depend on the analyst's choice of models—a widely recognized 'human dependence'. Deep learning methods developed recently enable faster inversion[10–12], yet the decisions governing measurement and analysis still demand considerable expertise. This poses a substantial barrier to inexperienced users, particularly in the characterization of optically anisotropic films.

Here we report an ellipsometry AI scientist whose scientific judgement is grounded in experience from digital twins with known ground truth. For one million twins generated by forward simulation with measured noise, a four-dimensional (4D) oracle evaluated every combination of optical model, number of incidence angles, integration time and analysis route against that truth. The resulting experience database (eDB) of more than 100 million success-or-failure verdicts guides the LLM's decisions through retrieval of analogous twins. On unseen isotropic digital twins, this experience eliminated about 70% of the failures and roughly halved the measurement cost. Across 118 real samples, including bare substrates, multilayer films and samples with in-plane or out-of-plane uniaxial optical anisotropy (optic axis parallel or normal to the surface, respectively), the AI scientist completed measurement and analysis without human intervention. It matched informed human experts in overall pass rate (84% versus 85%) with a 1.6-fold speed-up, and surpassed them on out-of-plane anisotropic films through deep-learning inversion. By transforming forward simulations into scientific experience, our approach offers a general route towards autonomous scientific judgement in model-based experimental science.

# Results

## Concept of the ellipsometry AI scientist

The central concept of our AI scientist is to equip the LLM with scientific experience acquired through virtual experimentation before it encounters real-world samples—an approach implemented in four phases (Fig. 1a). In Phase 1, we construct digital twins of ellipsometry experiments by incorporating experimentally measured noise into physically simulated spectra (Supplementary Note 1, Supplementary Figs. 1–3 and Supplementary Table 1), creating a realistic experimental environment in which the underlying material properties and sample structures are precisely known. In Phase 2, each digital twin is systematically analysed across a four-dimensional space comprising optical models, numbers of incidence angles, integration times and analysis routes. Each outcome is evaluated against the ground truth, and this experience is crystallized into a 4D oracle that reveals not only which experimental and analytical strategies succeed, but also which fail and under what conditions (Supplementary Note 2, Supplementary Figs. 4 and 5 and Supplementary Table 2). Each twin, together with its oracle, is one stored experience—one point of the galaxy-like cloud in Fig. 1a. The resulting eDB holds more than one million such experiences. For a sample under analysis, the AI scientist retrieves the points nearest to it and draws on their oracles (Query and Experience in Fig. 1a). In Phase 3, the autonomous capabilities of the AI scientist are quantitatively evaluated using previously unseen digital twins with known ground truth. In Phase 4, the AI scientist is deployed in the real world, where the true material properties and sample structures are unknown.

A defining principle of our AI scientist is that scientific decisions are guided by experience rather than prescribed instructions (Fig. 1b). Experienced scientists confronted with an unresolved inverse problem draw on their knowledge of similar problems, including unsuccessful attempts and the additional measurements that ultimately resolved them. The eDB provides the AI scientist with a comparable capability by linking the characteristics of inverse problems to the outcomes of alternative experimental and analytical strategies. In contrast to approaches that encode human experimental strategies in procedural instructions[5,6], the system prompt of our decision agent is deliberately minimal (Supplementary Note 3 and Supplementary Table 3): it defines the rules of experimentation—the objective, measurement costs, available actions and stopping criteria—but not the experimental strategy. The agent itself determines under what conditions to measure, how to analyse the data and when to stop by reasoning over relevant experiences retrieved from the eDB.

A second defining principle is the separation of rapid inference from physics-based checking, akin to the distinction between System 1 and System 2 in human cognition[13]. Although deep learning can rapidly generate candidate solutions to complex inverse problems, these solutions are not necessarily physically correct. We therefore use deep-learning ellipsometry (DLE)[12] as rapid scientific perception rather than a source of definitive answers. For the final characterization of real samples, we use Kramers–Kronig-consistent nonlinear regression wherever possible to ensure physical consistency.

To implement these principles, we employ three specialized LLM agents operating in a predefined sequence: a decision agent, a fitting agent and a report agent (Supplementary Note 4 and Supplementary Table 4). Rather than introducing a central supervisory agent, this architecture constrains inter-agent coordination to one-way hand-offs, preventing unproductive cycles between agents while preserving autonomy in scientific decision-making.

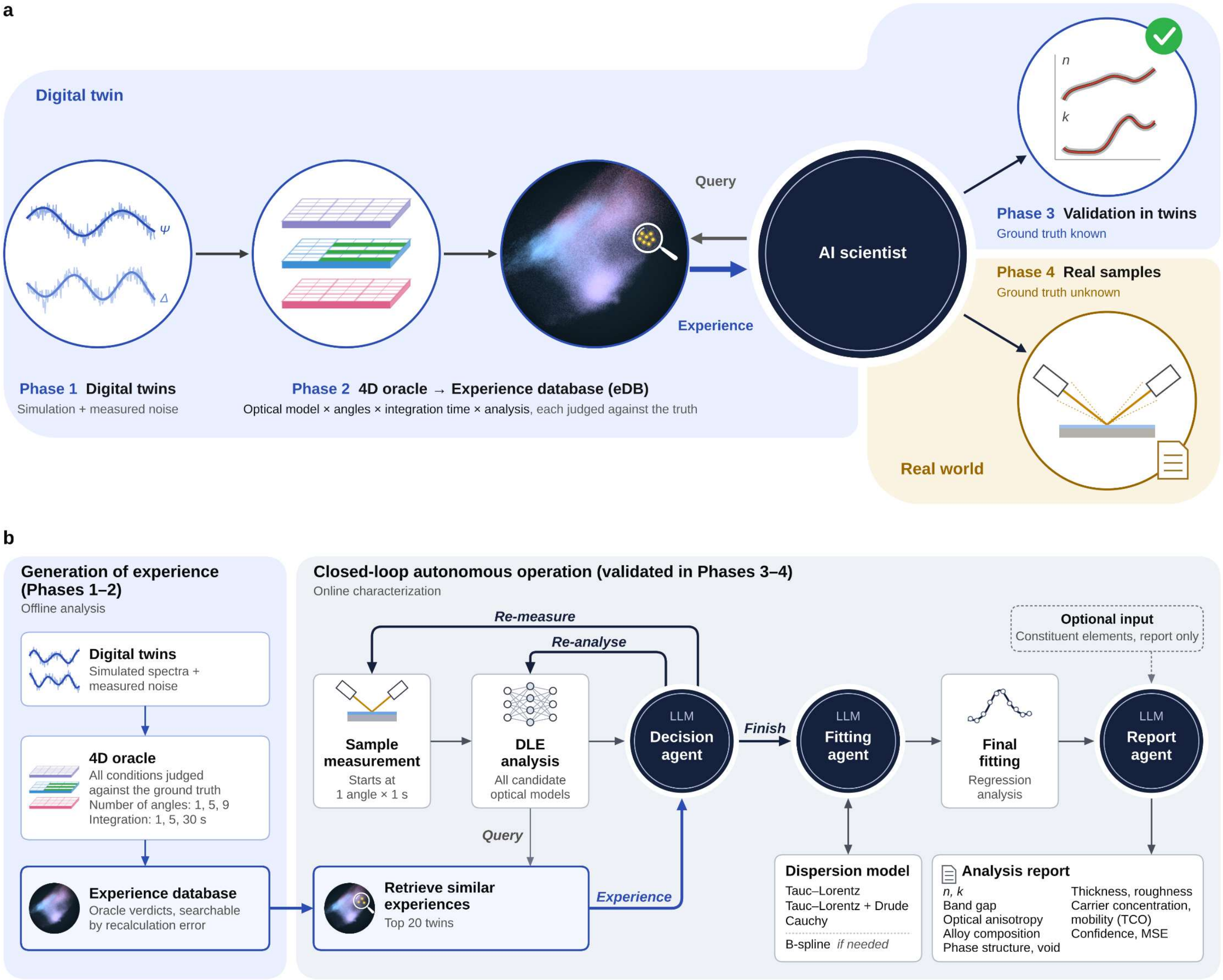

**Fig. 1 | Concept and workflow of the ellipsometry AI scientist. a,** Four-phase framework. Digital twins are generated by combining simulated ellipsometry spectra ($\psi$ and $\Delta$) with experimentally measured noise (Phase 1). A four-dimensional (4D) oracle evaluates all combinations of optical model, number of incidence angles, integration time and analysis route against the known ground truth, creating an experience database (eDB; Phase 2). The galaxy-like visualization corresponds to the actual distribution of digital twins in the eDB. The AI scientist uses retrieved experience to guide its decisions during validation on previously unseen twins (Phase 3) and deployment on real samples with unknown ground truth (Phase 4). **b,** Offline experience generation and online closed-loop characterization. The oracle evaluates measurements at one, five or nine incidence angles with integration times of 1, 5 or 30 s. Online characterization starts with a single-angle, 1-s measurement, followed by deep-learning ellipsometry (DLE) analysis of all candidate optical models. Spectral recalculation errors and other information from the DLE analyses are used to retrieve the 20 analogous twins and their oracle verdicts. A large language model (LLM) decision agent uses this experience to request further measurements, re-analyse the data or proceed to final fitting. An LLM fitting agent selects a dispersion model for final regression analysis, and an LLM report agent summarizes optical, structural and derived material properties, together with analysis confidence and mean squared error (MSE). Optional information about constituent elements is supplied only to the report agent. $n$, refractive index; $k$, extinction coefficient; TCO, transparent conducting oxide.

Starting with a minimal measurement at a single incidence angle and an integration time of 1 s, the system performs DLE analysis for all candidate optical models. The DLE framework comprises five complementary functions (Supplementary Note 5, Supplementary Figs. 6–10 and Supplementary Tables 5 and 6): substrate classification, optical model classification, thin-film material classification, spectral denoising and an *nkd* solver that simultaneously determines the optical constants [i.e., refractive index ($n$) and extinction coefficient ($k$)] and film thickness ($d$). The 20 nearest twins, termed analogous twins, are retrieved from the eDB using a 186-dimensional retrieval vector that incorporates discrepancies between the measured $\psi$ and $\Delta$ spectra and those recalculated from the DLE-derived optical constants and sample structure. Their outcomes are then presented to the decision agent as precedents, and the agent decides autonomously whether to re-measure the sample, re-analyse the data assuming optical anisotropy or finish the analysis. Sample analyses branch into distinct pathways for in-plane and out-of-plane uniaxial anisotropy (Supplementary Notes 6 and 7, Supplementary Figs. 11–13 and Supplementary Tables 7 and 8).

Once the decision agent concludes its analysis, the fitting agent selects appropriate dispersion models by referring to the ground-truth optical constants of the analogous twins and performs conventional nonlinear regression analysis against the measured spectra (Supplementary Note 8, Supplementary Fig. 14). The optical bandgap is then determined according to the sample type (Supplementary Table 9). The report agent subsequently integrates these results into a scientific report describing the optical properties, sample structure and derived material properties, together with an assessment of confidence (Supplementary Note 9, Supplementary Figs. 15–18 and Supplementary Tables 10–12).

## Experience-guided analysis of a digital twin

Figure 2a illustrates this approach for a digital twin of a ZnO:Ga film measured at a single angle of incidence (AoI) with an integration time of 1 s. The framework considers four optical models: roughness/bulk/substrate (RBS), bulk/substrate (BS), roughness/substrate (RS) and a flat substrate. For samples classified as flat substrates, the optical constants are determined directly from the measured spectra. The remaining three models are each evaluated using four analysis routes, yielding 12 analysis candidates. These routes comprise DLE-based prediction of optical constants and layer thicknesses using networks trained for semiconducting and transparent materials (S) or transparent conducting oxides (TCOs; T), and their subsequent thickness refinement (S+fit and T+fit), in which the predicted optical constants are held fixed while only the layer thicknesses are optimized by nonlinear least-squares fitting. In this example, none of the 12 candidates, under this initial measurement condition, meets the stopping criteria (see Methods).

For the analysis to proceed, a 186-dimensional retrieval vector is constructed from the 12 analysis candidates (Fig. 2b). This vector comprises 120 energy-resolved residuals in the ellipsometry *NCS* spectra, 36 overall residuals in *NCS*, $\psi$ and $\Delta$, 24 layer thicknesses (bulk layer thickness $d_b$ and surface roughness layer thickness $d_s$ for each candidate), and six optical model classification probabilities (see Methods). By encoding the spectral signatures of discrepancies across multiple optical models and analysis routes, the vector provides a fingerprint of the inverse

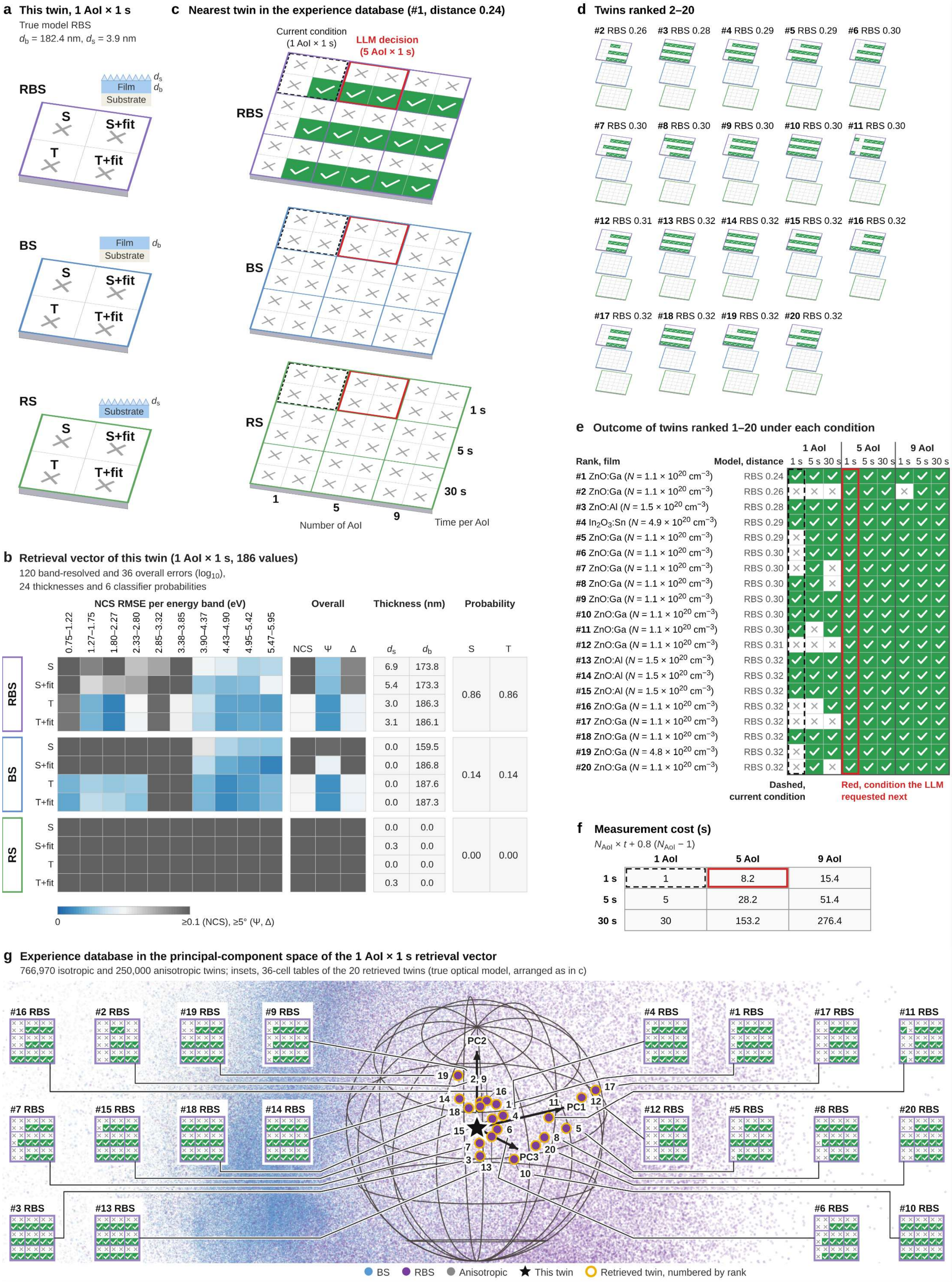

**b Retrieval vector of this twin (1 AoI × 1 s, 186 values)**

120 band-resolved and 36 overall errors ($\log_{10}$), 24 thicknesses and 6 classifier probabilities

| | | NCS RMSE per energy band (eV) | | | | | | | | | | Overall | | | Thickness (nm) | | Probability | |
|---|---|---|---|---|---|---|---|---|---|---|---|---|---|---|---|---|---|---|
| | | 0.75–1.22 | 1.27–1.75 | 1.80–2.27 | 2.33–2.80 | 2.85–3.32 | 3.38–3.85 | 3.90–4.37 | 4.43–4.90 | 4.95–5.42 | 5.47–5.95 | NCS | $\Psi$ | $\Delta$ | $d_s$ | $d_b$ | S | T |
| RBS | S | | | | | | | | | | | | | | 6.9 | 173.8 | 0.86 | 0.86 |
| | S+fit | | | | | | | | | | | | | | 5.4 | 173.3 | | |
| | T | | | | | | | | | | | | | | 3.0 | 186.3 | | |
| | T+fit | | | | | | | | | | | | | | 3.1 | 186.1 | | |
| BS | S | | | | | | | | | | | | | | 0.0 | 159.5 | 0.14 | 0.14 |
| | S+fit | | | | | | | | | | | | | | 0.0 | 186.8 | | |
| | T | | | | | | | | | | | | | | 0.0 | 187.6 | | |
| | T+fit | | | | | | | | | | | | | | 0.0 | 187.3 | | |
| RS | S | | | | | | | | | | | | | | 0.0 | 0.0 | 0.00 | 0.00 |
| | S+fit | | | | | | | | | | | | | | 0.3 | 0.0 | | |
| | T | | | | | | | | | | | | | | 0.0 | 0.0 | | |
| | T+fit | | | | | | | | | | | | | | 0.3 | 0.0 | | |

**e Outcome of twins ranked 1–20 under each condition**

| | | 1 AoI | | | 5 AoI | | | 9 AoI | | |
|---|---|---|---|---|---|---|---|---|---|---|
| **Rank, film** | **Model, distance** | 1 s | 5 s | 30 s | 1 s | 5 s | 30 s | 1 s | 5 s | 30 s |
| **#1** ZnO:Ga ($N = 1.1 \times 10^{20}$ $cm^{-3}$) | RBS 0.24 | ✓ | ✓ | ✓ | ✓ | ✓ | ✓ | ✓ | ✓ | ✓ |
| **#2** ZnO:Ga ($N = 1.1 \times 10^{20}$ $cm^{-3}$) | RBS 0.26 | × | × | × | ✓ | ✓ | ✓ | × | ✓ | ✓ |
| **#3** ZnO:Al ($N = 1.5 \times 10^{20}$ $cm^{-3}$) | RBS 0.28 | ✓ | ✓ | ✓ | ✓ | ✓ | ✓ | ✓ | ✓ | ✓ |
| **#4** $In_2O_3$:Sn ($N = 4.9 \times 10^{20}$ $cm^{-3}$) | RBS 0.29 | ✓ | ✓ | ✓ | ✓ | ✓ | ✓ | ✓ | ✓ | ✓ |
| **#5** ZnO:Ga ($N = 1.1 \times 10^{20}$ $cm^{-3}$) | RBS 0.29 | × | ✓ | ✓ | ✓ | ✓ | ✓ | ✓ | ✓ | ✓ |
| **#6** ZnO:Ga ($N = 1.1 \times 10^{20}$ $cm^{-3}$) | RBS 0.30 | × | ✓ | ✓ | ✓ | ✓ | ✓ | ✓ | ✓ | ✓ |
| **#7** ZnO:Ga ($N = 1.1 \times 10^{20}$ $cm^{-3}$) | RBS 0.30 | × | ✓ | × | ✓ | ✓ | ✓ | ✓ | ✓ | ✓ |
| **#8** ZnO:Ga ($N = 1.1 \times 10^{20}$ $cm^{-3}$) | RBS 0.30 | ✓ | ✓ | × | ✓ | ✓ | ✓ | ✓ | ✓ | ✓ |
| **#9** ZnO:Ga ($N = 1.1 \times 10^{20}$ $cm^{-3}$) | RBS 0.30 | ✓ | ✓ | ✓ | ✓ | ✓ | ✓ | ✓ | ✓ | ✓ |
| **#10** ZnO:Ga ($N = 1.1 \times 10^{20}$ $cm^{-3}$) | RBS 0.30 | ✓ | ✓ | ✓ | ✓ | ✓ | ✓ | ✓ | ✓ | ✓ |
| **#11** ZnO:Ga ($N = 1.1 \times 10^{20}$ $cm^{-3}$) | RBS 0.30 | ✓ | × | ✓ | ✓ | ✓ | ✓ | ✓ | ✓ | ✓ |
| **#12** ZnO:Ga ($N = 1.1 \times 10^{20}$ $cm^{-3}$) | RBS 0.31 | × | × | × | ✓ | ✓ | ✓ | ✓ | ✓ | ✓ |
| **#13** ZnO:Al ($N = 1.5 \times 10^{20}$ $cm^{-3}$) | RBS 0.32 | ✓ | ✓ | ✓ | ✓ | ✓ | ✓ | ✓ | ✓ | ✓ |
| **#14** ZnO:Al ($N = 1.5 \times 10^{20}$ $cm^{-3}$) | RBS 0.32 | ✓ | ✓ | ✓ | ✓ | ✓ | ✓ | ✓ | ✓ | ✓ |
| **#15** ZnO:Al ($N = 1.5 \times 10^{20}$ $cm^{-3}$) | RBS 0.32 | ✓ | ✓ | ✓ | ✓ | ✓ | ✓ | ✓ | ✓ | ✓ |
| **#16** ZnO:Ga ($N = 1.1 \times 10^{20}$ $cm^{-3}$) | RBS 0.32 | × | × | ✓ | ✓ | ✓ | ✓ | ✓ | ✓ | ✓ |
| **#17** ZnO:Ga ($N = 1.1 \times 10^{20}$ $cm^{-3}$) | RBS 0.32 | × | × | × | ✓ | ✓ | ✓ | ✓ | ✓ | ✓ |
| **#18** ZnO:Ga ($N = 1.1 \times 10^{20}$ $cm^{-3}$) | RBS 0.32 | ✓ | ✓ | ✓ | ✓ | ✓ | ✓ | ✓ | ✓ | ✓ |
| **#19** ZnO:Ga ($N = 4.8 \times 10^{20}$ $cm^{-3}$) | RBS 0.32 | × | ✓ | ✓ | ✓ | ✓ | ✓ | ✓ | ✓ | ✓ |
| **#20** ZnO:Ga ($N = 1.1 \times 10^{20}$ $cm^{-3}$) | RBS 0.32 | × | ✓ | × | ✓ | ✓ | ✓ | ✓ | ✓ | ✓ |

**Dashed, current condition**

**Red, condition the LLM requested next**

**f Measurement cost (s)**

$N_{AoI} \times t + 0.8\,(N_{AoI} - 1)$

| | 1 AoI | 5 AoI | 9 AoI |
|---|---|---|---|
| **1 s** | 1 | 8.2 | 15.4 |
| **5 s** | 5 | 28.2 | 51.4 |
| **30 s** | 30 | 153.2 | 276.4 |

**Fig. 2 | Experience-guided analysis of a ZnO:Ga digital twin. a,** Initial analysis at one angle of incidence (AoI) with 1 s integration. The ground truth roughness/bulk/substrate (RBS) structure has $d_b$ and $d_s$ of 182.4 and 3.9 nm,

respectively. The RBS, bulk/substrate (BS) and roughness/substrate (RS) models are combined with DLE networks for semiconducting and transparent materials (S) or transparent conducting oxides (T), with or without subsequent thickness fitting (+fit). All 12 candidates fail to meet the stopping criteria. **b,** The 186-dimensional retrieval vector comprises 120 band-resolved and 36 overall spectral recalculation errors, 24 thickness estimates and six classifier probabilities (RBS, BS and RS for each of S and T). *NCS* denotes $N = \cos 2\psi$, $C = \sin 2\psi \cos \Delta$ and $S = \sin 2\psi \sin \Delta$. **c,d,** Four-dimensional oracle outcomes for the nearest twin (**c**) and those ranked 2–20 (**d**), spanning optical model, analysis route, AoI number and integration time. Green ticks and grey crosses indicate success and failure, respectively. Black dashed outlines indicate the current condition; red outlines indicate the next condition requested by the large language model (LLM). **e,** Outcomes across the 20 analogous twins. At the requested condition (five AoIs, 1 s each; 8.2 s), every twin has at least one successful analysis route. $N$ shows the free carrier concentration. **f,** Measurement costs calculated as $N_{AoI} \times t + 0.8(N_{AoI} - 1)$, with $N_{AoI}$ angles, integration time $t$ seconds per angle and 0.8 s per angle change. **g,** Projection of 766,970 isotropic and 250,000 anisotropic twins onto the first three principal components of the retrieval vectors obtained at 1 AoI with an integration time of 1 s. The star marks the target; numbered yellow circles indicate analogous twins. Insets show 36 oracle outcomes for each analogous twin’s true optical model, covering four analysis routes and nine measurement conditions.

problem.

Importantly, retrieval is based on the similarity of inverse problems rather than the similarity of materials themselves. This distinction allows the AI scientist to identify relevant experiences without prior knowledge of the true material properties or sample structure—precisely the quantities that the experiment seeks to determine.

Using this representation, 20 analogous twins are retrieved from the eDB. The nearest twin is another ZnO:Ga film (Fig. 2c). Each isotropic analogous twin provides a 4D oracle encoding the success or failure of every analysis across three numbers of AoIs (one, five or nine), three integration times (1, 5 or 30 s), three optical models (RBS, BS, RS) and four analysis routes—$3 \times 3 \times 3 \times 4 = 108$ verdicts in total (Fig. 2c,d). With more than one million experiences, the eDB thus holds over 100 million verdicts.

The outcomes of the analogous twins are summarized for each measurement condition (Fig. 2e) and presented to the decision agent together with the associated measurement costs (Fig. 2f). Under the initial condition, only 11 of the 20 analogous twins are successfully analysed, and increasing the integration time to 30 s at a single AoI only raises this number to 14, whereas all 20 succeed with five AoIs at 1 s per angle. Given this experience, the decision agent selects this condition, at a measurement cost of 8.2 s. Thus, the analogous twins inform not merely how much additional data to acquire, but which additional data are likely to be informative.

Figure 2g visualizes the analogous twins in the principal-component space of the database (the cloud of Fig. 1a). The analogous twins span three conducting oxides, mostly ZnO:Ga like the current sample, and share its RBS structure, illustrating how experience can be transferred between samples through the similarity of their inverse problems. This framework goes beyond conventional knowledge retrieval. Rather than retrieving information about what is known, the AI scientist retrieves precedents that show which actions are likely to work.

Figure 3 illustrates how the AI scientist uses experience to guide scientific judgement for the digital twin examined in Fig. 2. At the initial measurement, no candidate met the stopping criteria of the decision agent (see Methods), and the lowest residual belonged to a structure without a roughness layer (BS–T+fit; Fig. 3a), whereas all 20 analogous twins had the RBS structure. Drawing on oracle-derived experience, the agent also concluded that the sample was optically isotropic on the basis of the anisotropic-to-isotropic mean-squared-error (MSE) ratios of the 20 analogous twins, $\mathrm{MSE_{aniso}/MSE_{iso}}$, where $\mathrm{MSE_{aniso}}$ and $\mathrm{MSE_{iso}}$ are derived from DLE analyses assuming anisotropic and isotropic optical properties, respectively (see Methods). Because all 20 had also been solved with five AoIs at 1 s, it increased the number of AoIs rather than the integration time and subsequently adopted the correct RBS structure, although the classifier then favored BS (Step 2 in Fig. 3a). The total measurement time was 9.2 s.

In Fig. 3b, the fitting agent received the DLE-derived optical constants and the thin-film classification result indicating a TCO. It identified free-carrier absorption in the optical constants and, supported by analogous twins, selected a Drude + Tauc–Lorentz (TL) model[14,15]. The resulting optical constants reproduced the ground truth with mean absolute errors of only 0.0004 for $n$ and 0.0001 for $k$, and the estimated film thickness was 182.5 nm, compared with the true value of 182.4 nm (Fig. 3c).

Additional analysis examples for a uniaxially anisotropic film (Extended Data Fig. 1) and a transparent film (Extended Data Fig. 2) demonstrate the AI scientist’s ability to make sophisticated scientific judgements. In the analysis of optical anisotropy, the incorporation of the $\mathrm{MSE_{aniso}/MSE_{iso}}$ value in the judgement proved particularly effective (see Methods and Supplementary Note 6).

## Validation in unseen digital twins (Phase 3)

We next evaluated the autonomous decision-making capabilities of the AI scientist on 1,128 previously unseen digital twins (Fig. 4 and Supplementary Note 6). To assess the decision agent independently of the fitting agent and reduce computation time, we disabled the fitting agent in this analysis. For isotropic and out-of-plane anisotropic twins, only those with at least one successful analysis candidate in the 4D oracle were included. With Claude Fable 5.2 as the decision agent and an eDB of 1.02 million twins, 1,044 twins (92.6%) met the success criteria (see Methods) (Fig. 4a): 597 isotropic (97.7%), 427 out-of-plane anisotropic (85.9%) and all 20 in-plane anisotropic twins (fixed procedure, no LLM; see Methods and Supplementary Note 7). In 780 cases, the agent revised the initial measurement conditions, optical model or both, highlighting the importance of adaptive scientific decision-making.

For the 611 isotropic twins, Fig. 4b shows a key result: both the eDB and the reasoning capability of the LLM are needed for a high success rate at low measurement cost. Without an LLM, the eDB alone solved only 85.9% and 87.6%, following the nearest twin (top-1) or majority voting among the 20 analogous twins (top-20), respectively. In contrast, without the eDB, Fable 5.2 and the locally run Qwen3.8-Flash-Next solved 92.5% and 88.5% at mean

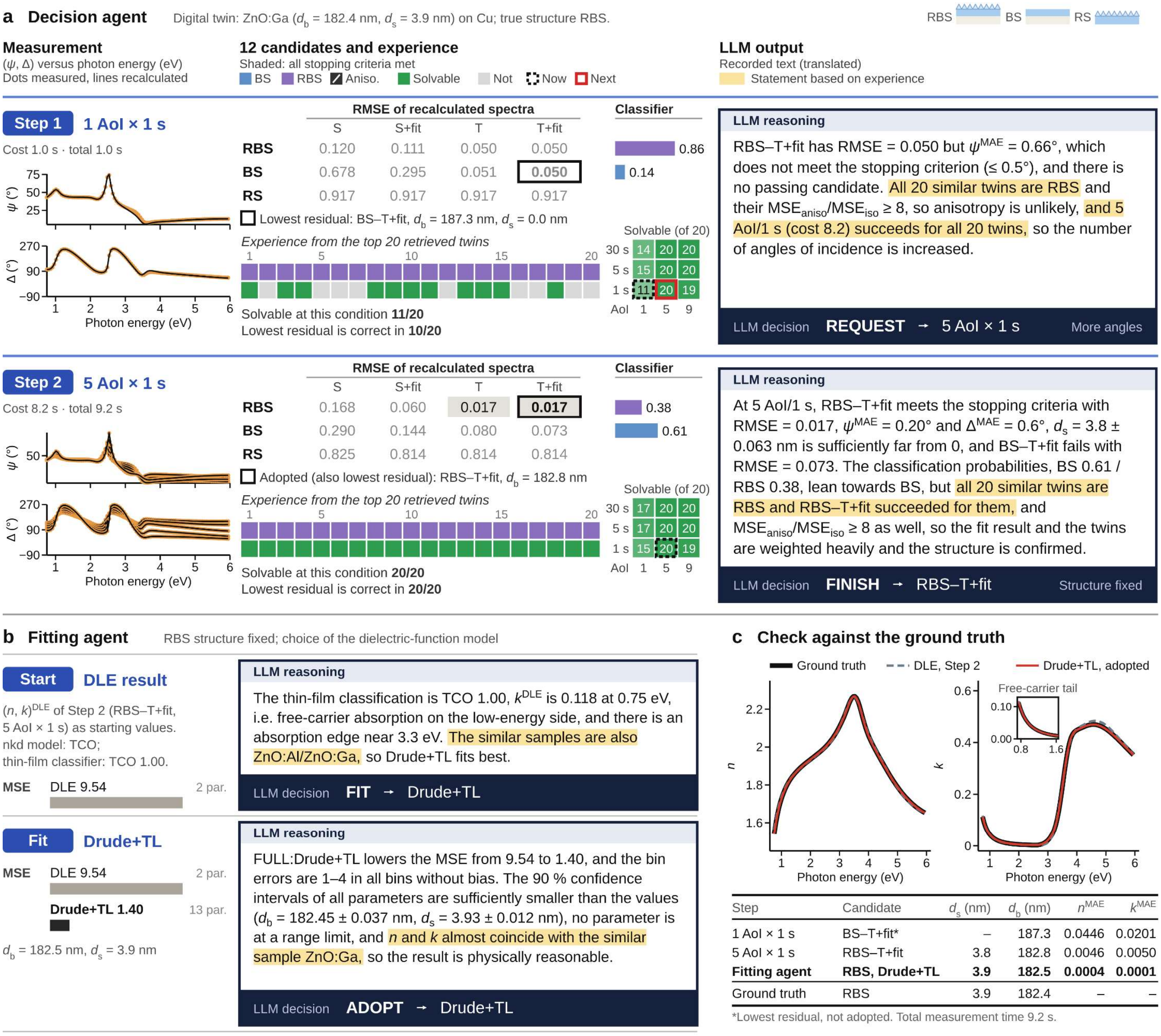

RMSE of recalculated spectra

| | S | S+fit | T | T+fit |
|---|---|---|---|---|
| **RBS** | 0.120 | 0.111 | 0.050 | 0.050 |
| **BS** | 0.678 | 0.295 | 0.051 | **0.050** |
| **RS** | 0.917 | 0.917 | 0.917 | 0.917 |

Solvable (of 20)

| AoI | 1 | 5 | 9 |
|---|---|---|---|
| 30 s | 14 | 20 | 20 |
| 5 s | 15 | 20 | 20 |
| 1 s | 11 | 20 | 19 |

RMSE of recalculated spectra

| | S | S+fit | T | T+fit |
|---|---|---|---|---|
| **RBS** | 0.168 | 0.060 | 0.017 | **0.017** |
| **BS** | 0.290 | 0.144 | 0.080 | 0.073 |
| **RS** | 0.825 | 0.814 | 0.814 | 0.814 |

Solvable (of 20)

| AoI | 1 | 5 | 9 |
|---|---|---|---|
| 30 s | 17 | 20 | 20 |
| 5 s | 17 | 20 | 20 |
| 1 s | 15 | 20 | 19 |

| Step | Candidate | $d_s$ (nm) | $d_b$ (nm) | $n^{MAE}$ | $k^{MAE}$ |
|---|---|---|---|---|---|
| 1 AoI × 1 s | BS–T+fit* | – | 187.3 | 0.0446 | 0.0201 |
| 5 AoI × 1 s | RBS–T+fit | 3.8 | 182.8 | 0.0046 | 0.0050 |
| **Fitting agent** | **RBS, Drude+TL** | **3.9** | **182.5** | **0.0004** | **0.0001** |
| Ground truth | RBS | 3.9 | 182.4 | – | – |

*Lowest residual, not adopted. Total measurement time 9.2 s.

**Fig. 3 | Experience-guided autonomous characterization of a ZnO:Ga digital twin. a,** Measurement and analysis of a ZnO:Ga film on Cu, with ground-truth bulk and surface-roughness thicknesses of 182.4 and 3.9 nm, respectively. Dots and lines denote simulated measurements and recalculated spectra, respectively. Tables show root-mean-square errors (RMSEs or $NCS^{RMSE}$) of the recalculated spectra for 12 candidates; square shading marks those meeting all stopping criteria. The candidates combine three optical models—roughness/bulk/substrate (RBS), bulk/substrate (BS) and roughness/substrate (RS)—with four analysis routes: deep-learning ellipsometry (DLE) networks for semiconducting and transparent materials (S) or transparent conducting oxides (T), with or without subsequent thickness fitting (+fit). For the 20 analogous twins, strips show the true optical model (upper) and oracle-assessed solvability under the current condition (lower), and grids give the number solvable under each condition; dashed black and solid red outlines indicate current and requested conditions, respectively. $\psi^{MAE}$ and $\Delta^{MAE}$ represent mean absolute errors in $\psi$ and $\Delta$ (see Methods). At one angle of incidence (AoI) and a 1-s integration time, no candidate satisfies all stopping criteria. Guided by the analogous twins, the decision agent requests five AoIs at 1 s and adopts RBS–T+fit despite the classifier favoring BS. Total measurement time is 9.2 s. **b**, With RBS fixed, the fitting agent uses DLE-derived optical constants and retrieved experience to select a Drude plus Tauc–Lorentz (Drude+TL) dielectric-function model. The mean squared error (MSE; par., free parameters) decreases from 9.54 to 1.40. **c,**

Refractive index $n$, extinction coefficient $k$ and layer thicknesses compared with ground truth. The adopted fit gives bulk and roughness thicknesses of 182.5 and 3.9 nm and mean absolute errors of 0.0004 and 0.0001 for $n$ and $k$, respectively. The inset highlights the free-carrier absorption tail. In **a** and **b**, large language model (LLM) outputs are translated from Japanese, with selected passages edited for readability; yellow highlighting indicates LLM statements based on experience retrieved from the eDB.

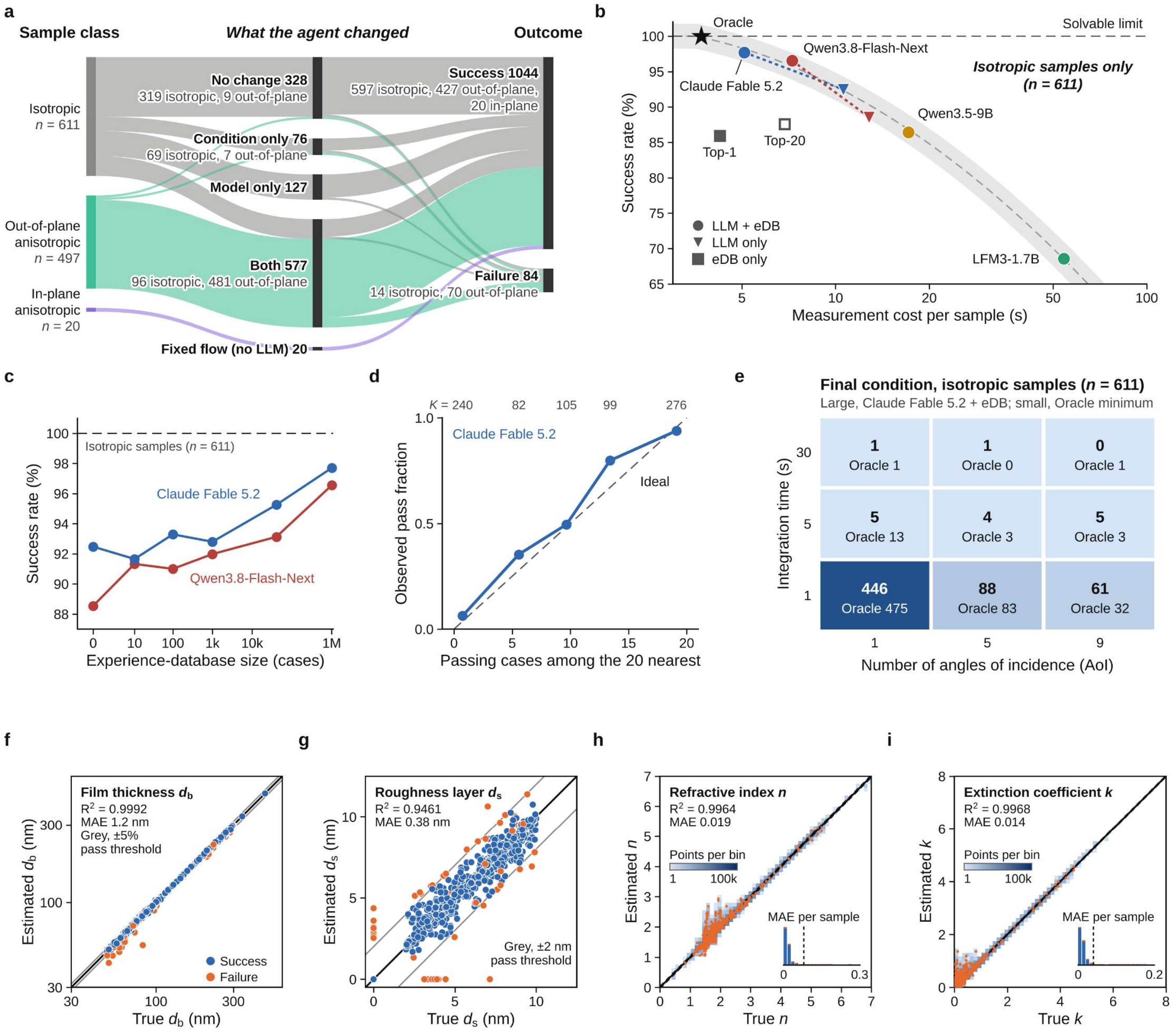

**Fig. 4 | Digital-twin evaluation by the ellipsometry AI scientist.** **a,** Decision pathways and outcomes for 1,128 test twins: 611 isotropic, 497 with out-of-plane uniaxial anisotropy and 20 with in-plane uniaxial anisotropy. Flow widths represent sample counts. Flows distinguish changes to measurement conditions, optical models, both or neither. In-plane samples follow a fixed workflow without an LLM. Overall, 1,044 twins succeeded and 84 failed. **b,** Success rate versus measurement cost for isotropic twins, comparing LLMs with an experience database (eDB; circles), LLMs alone (triangles), and eDB-only baselines (squares; Top-1 and Top-20). The star denotes the oracle; the horizontal dashed line marks the solvable limit. Measurement cost includes acquisition time and arm movements. The grey curve and shading illustrate the LLM scaling trend. **c,** Success rate versus eDB size for Claude Fable 5.2 and

Qwen3.8-Flash-Next. **d,** Calibration for Claude Fable 5.2: observed success rate versus the number of passing cases among the 20 analogous twins. The dashed line indicates ideal calibration, and $K$ represents the number of decisions in each bin. **e,** Distribution of final measurement conditions. Cell counts compare Claude Fable 5.2 + eDB (large numbers) with minimum-cost oracle solutions (small numbers). Panels **b**, **c,** and **e** use 611 isotropic twins. **f–i,** Estimated versus true film thickness, $d_b$ (**f**), roughness-layer thickness, $d_s$ (**g**), refractive index, $n$ (**h**), and extinction coefficient, $k$ (**i**), for all test twins in **a**. Blue and orange denote successful and failed analyses, respectively; blue intensity in **h** and **i** represents point density. Black diagonals indicate exact agreement; grey lines mark thickness pass thresholds (±5% for $d_b$ and ±2 nm for $d_s$). Insets show per-sample mean absolute error (MAE) distributions, with dashed lines marking pass thresholds. Coefficients of determination $R^2$ and MAEs are indicated.

cumulative measurement costs of 10.6 and 12.8 s, about three times that of the oracle (3.7 s; every twin solved under its cheapest sufficient condition). Together (LLM + eDB), they approached the oracle, reaching 97.7% at 5.1 s and 96.6% at 7.2 s: the eDB eliminated about 70% of the failures of both LLMs (from 46 to 14 for Fable 5.2 and from 70 to 21 for Qwen3.8-Flash-Next) and roughly halved their costs. In contrast, smaller LLMs fell short even with the same eDB: Qwen3.5-9B and LFM3-1.7B reached only 86.4% at 17.1 s and 68.6% at 54.2 s. Smaller LLMs failed more often because they adopted incorrect candidates or generated malformed outputs. More detailed results are summarized in Extended Data Table 1.

Increasing the eDB size is also decisive (Fig. 4c), improving the success rates of both LLMs, reaching 97.7% for Fable 5.2 and 96.6% for Qwen3.8-Flash-Next at one million twins. Remarkably, the fraction of successes among the 20 analogous twins closely tracked the observed success rate (Fig. 4d), demonstrating the predictive value of retrieved experience. The agent's final measurement conditions were distributed much like those of the oracle (Fig. 4e): 446 isotropic twins were concluded at the initial single-angle, 1-s measurement (oracle, 475), and most of the others with more AoIs rather than longer integration. The physical parameters obtained for all test twins showed excellent agreement with the ground truth, with mean absolute errors of 1.2 nm ($d_b$), 0.38 nm ($d_s$), 0.019 ($n$) and 0.014 ($k$) (Fig. 4f–i).

## Fully autonomous, closed-loop characterization of real-world samples (Phase 4)

In Phase 4, we deployed the AI scientist on an ellipsometer for fully autonomous, closed-loop measurement and analysis (Fig. 5 and Supplementary Video 1). We evaluated its performance on 118 real samples spanning metals, semiconductors, organic materials, transparent materials, dielectrics and transparent conducting oxides. These failed analyses; yellow shading identifies samples not passed by the expert. The dashed MSE reference line marks 10. Lower rows indicate the AI’s final AoI count, integration time and changes in the optical model; dashed lines denote the expert’s nine-AoI, 30-s conditions.

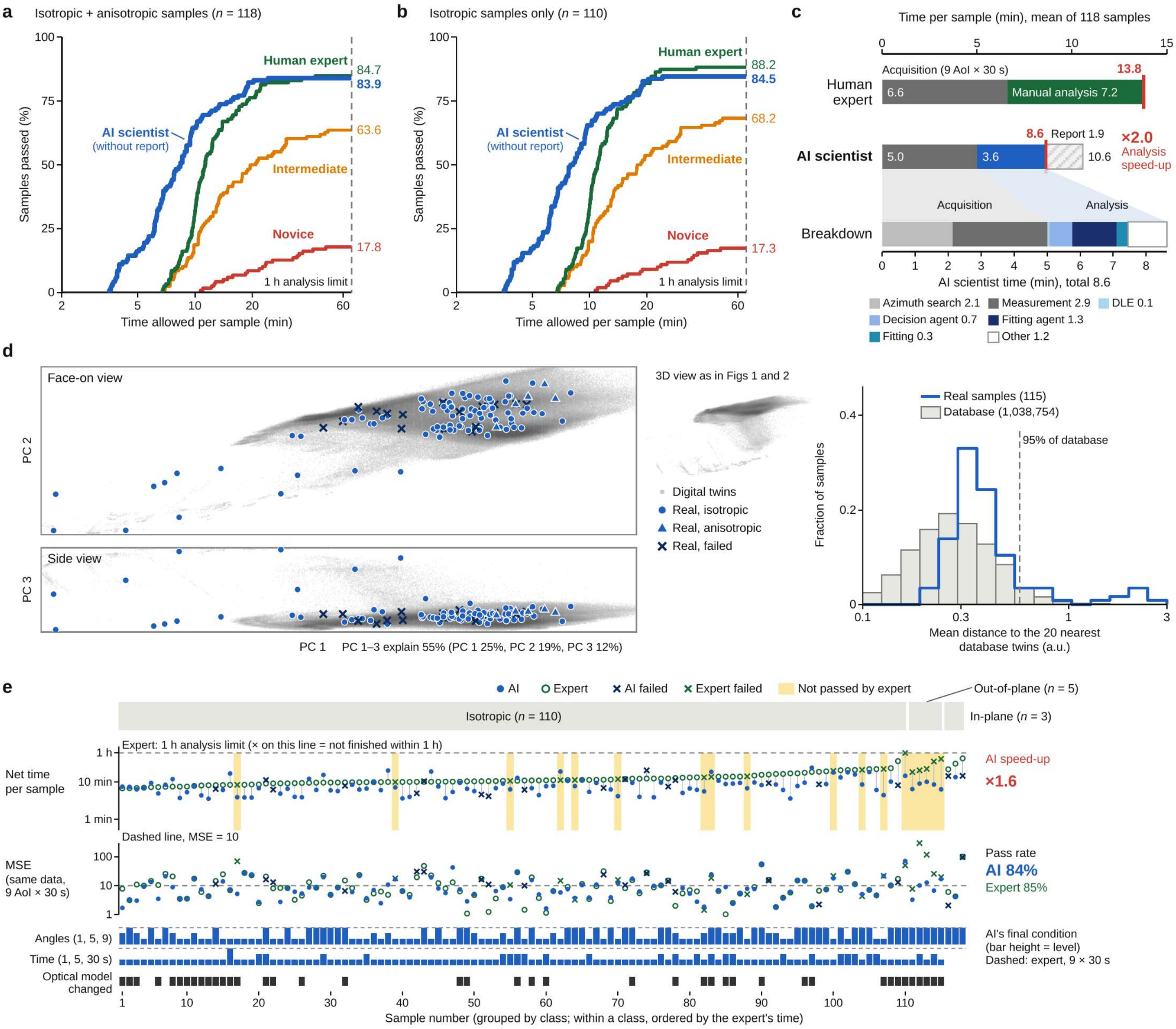

**Fig. 5 | Experimental benchmarking of the AI scientist against human analysts. a,b,** Cumulative pass rates versus total time per sample for all 118 samples **(a)** and 110 isotropic samples **(b)**. Blue, AI scientist; green, expert; orange, intermediate; red, novice. AI times exclude report generation. Overall pass rates are 83.9%, 84.7%, 63.6% and 17.8%, respectively. Dashed lines at 66.6 min indicate the expert’s 1-h analysis limit plus 6.6 min of acquisition. **c,** Mean acquisition and analysis times across 118 samples. The expert requires 13.8 min (6.6-min acquisition and 7.2-min analysis), compared with 8.6 min for the AI scientist (5.0 and 3.6 min, respectively), yielding 1.6-fold overall and 2.0-fold analysis speed-ups. Report generation adds 1.9 min, for a total of 10.6 min. The expanded bar resolves individual AI operations. **d,** Principal component projections of 1,038,754 digital twins (grey) and 115 real samples. Circles, isotropic samples; triangles, anisotropic samples; crosses, failed AI analyses. The first three components explain 55% of the variance. Histograms show distributions of mean distances to the 20 analogous twins; the dashed line marks the database distribution’s 95th percentile. **e,** Per-sample comparison, grouped into isotropic ($n = 110$), out-of-plane anisotropic ($n = 5$) and in-plane anisotropic ($n = 3$) classes and ordered within each class by the expert’s time (Supplementary Table 13). Upper rows show total acquisition and analysis time, excluding report generation, and mean squared error (MSE) evaluated using identical reference data (nine angles of incidence (AoIs), 30 s). For samples with in-plane anisotropy, these data were acquired at both principal-axis azimuths. Crosses indicate

comprised 110 isotropic and eight anisotropic samples (five out-of-plane and three in-plane), ranging from bare substrates to multilayer structures (Supplementary Note 10 and Supplementary Table 13). Three human analysts were selected for each of three experience levels—expert, intermediate and novice—corresponding broadly to one year, one month and one week of experience in manual ellipsometry analysis, respectively (see Methods). Importantly, all the human analysts had detailed prior knowledge of the film and substrate materials, the basic layer structure and the presence and direction of optical anisotropy for each sample. The experts and, for some samples, the intermediates also knew from experience the likely optical models, the expected spectral shapes of the optical functions and the approximate bandgaps. By contrast, the AI scientist was given no sample-specific information for measurement and analysis.

Despite this disparity in prior knowledge, the AI scientist successfully characterized 83.9% of the samples without human intervention, achieving a pass rate comparable to that of human experts (84.7%) and substantially exceeding those of intermediate (63.6%) and novice (17.8%) analysts in a shorter time (Fig. 5a). For isotropic samples (Fig. 5b), the experts slightly outperformed the AI scientist (88.2% versus 84.5%). Of the 19 samples (17 isotropic and two anisotropic) that the experts passed but the AI scientist failed, seven were hydrogenated amorphous silicon (a-Si:H) films in which the AI scientist introduced fictitious peaks, and two were analysed without a surface roughness layer, whereas two $MgF_2$ films were wrongly analysed as anisotropic (Supplementary Note 11 and Supplementary Fig. 19d). In these cases, the experts analysed the samples correctly by relying on prior knowledge. We find that most failures occurred in the fitting agent rather than the decision agent.

Across all 118 samples, the mean time per sample was 8.6 min for the AI scientist (or 10.6 min including automated report generation), compared with 13.8 min for the expert workflow (Fig. 5c). In total, the 118 samples took the AI scientist 17.0 h (20.8 h including reports), against 27.1 h for the experts. LLM decision-making accounted for only 2.0 min, whereas 2.1 min was spent on the azimuth search that tests for in-plane anisotropy, not performed in human characterization. If in-plane anisotropy can be excluded beforehand, this search is unnecessary and the time per sample falls to 6.5 min, a 2.1-fold speed improvement over the experts. The AI scientist's analysis time alone was half that of the experts (3.6 versus 7.2 min).

The 115 samples analysed with eDB retrieval, excluding the three in-plane anisotropic samples, fell largely within the twin distribution, both in principal-component space and in mean distance to the 20 analogous twins (Fig. 5d).

Figure 5e summarizes all 118 individual analyses. The AI scientist successfully characterized six of the eight anisotropic samples, compared with only three for the experts. Three films on multilayer structures (TCO-coated glass) have no counterpart in the eDB, yet all three passed. Virtual experience can thus guide autonomous characterization of real materials, including structures not represented in the simulations.

Figure 6 presents representative autonomous analyses of the samples shown in Fig. 5e, including bare substrates, thin films, multilayers and uniaxially anisotropic samples. The quantities highlighted in pale yellow were extracted from the scientific reports generated automatically by the report agent. These physical quantities obtained from more advanced optical-constants analyses include void volume fraction (Fig. 6d), alloy composition[16,17] (Fig. 6e), optical carrier concentration and mobility[18] (Fig. 6f), orientation order parameter $S$[19] (Fig. 6h), bandgap $E_g$ and high-frequency refractive index[8] $n_\infty = \varepsilon_\infty^{1/2}$.

The extracted optical constants agree reasonably with earlier results[17,20–26]; the n-butyl anilino squaraine (n-BSQ) anisotropic spectra agree closely with those obtained from a multi-sample analysis[25] (Supplementary Fig. 20). The report agent retrieves reference materials with similar optical constants and fits their responses to the obtained spectra, incorporating a void fraction where appropriate (Fig. 6d). It additionally retrieves candidate materials whose first-principles bandgaps, calculated using the Heyd–Scuseria–Ernzerhof (HSE) hybrid functional[27], are close to the optically determined gap. Example reports and details of these advanced analyses are provided in Supplementary Note 9.

## Discussion

Our results demonstrate that experience itself can be artificially generated and used by an AI scientist to make expert-level decisions in experimental science. Crystallized into the 4D oracle, this experience allows the AI scientist to draw on earlier successes and failures when choosing its next action, offering a route to expertise traditionally acquired through one to two years of experimental practice. However, this experience is verified against ground truth only for the structures and measurements covered by the twins and oracle. The current work does not consider depolarization from backside reflection or thickness non-uniformity[8], and films with biaxial anisotropy or a tilted optic axis would require Mueller-matrix ellipsometry[28,29]. Even widely used optical-constant databases cover only several hundred materials[20,30]; larger databases could support more advanced analyses of mixed-phase materials. High-accuracy density-functional optical-constant calculations[31] could also contribute to constructing such databases[32].

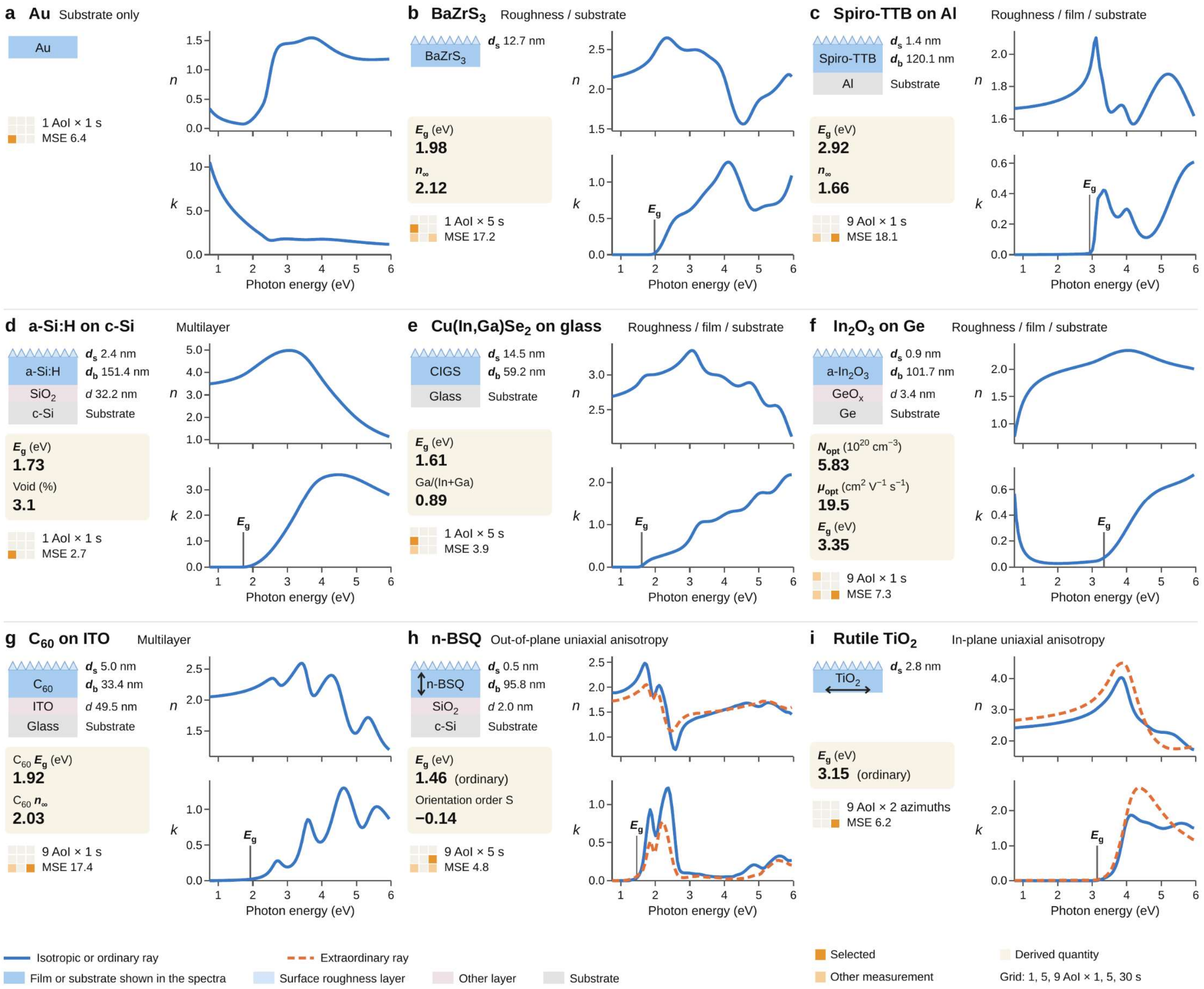

**Fig. 6 | Autonomous characterization of diverse materials and structures.**

**a–i**, Representative results for Au (**a**), $BaZrS_3$ (**b**), Spiro-TTB on Al (**c**), hydrogenated amorphous silicon (a-Si:H) on c-Si **(d)**, $Cu(In,Ga)Se_2$ on glass (**e**), amorphous $In_2O_3$ on Ge (**f**), $C_{60}$ on indium tin oxide (ITO)/glass (**g**), n-BSQ (n-butyl anilino squaraine) with out-of-plane uniaxial anisotropy (**h**) and rutile $TiO_2$ with in-plane uniaxial anisotropy (**i**). Corresponding sample numbers in Fig. 5e are #26 (**a**), #102 (**b**), #72 (**c**), #23 (**d**), #55 (**e**), #27 (**f**), #67 (**g**), #114 (**h**) and #117 (**i**). Schematics show the selected optical models and layer thicknesses; $d_s$, $d_b$ and $d$ denote surface-roughness, film and additional-layer thicknesses, respectively. Arrows in **h** and **i** indicate the optic-axis directions. The refractive index $n$ and extinction coefficient $k$ are plotted against photon energy. Solid blue curves represent isotropic or ordinary components, and dashed orange curves represent extraordinary components. Shaded boxes summarize material properties extracted by the report agent, including bandgaps, high-frequency refractive indices $n_\infty$, void fraction, composition, optical carrier concentration $N_{opt}$, optical mobility $\mu_{opt}$ and the orientation order parameter $S$. Vertical markers indicate the optical bandgap $E_g$; values in **h** and **i** refer to the ordinary component. The grids summarize measurement settings for combinations of one, five or nine angles of incidence (AoIs) and integration times of 1, 5 or 30 s. Dark and pale orange indicate the selected and other measured settings, respectively. Two sample azimuths were used in **i**. MSE quantifies the agreement between measured and calculated ellipsometry spectra for the selected setting, as given in the scientific report.

# Methods

## Measurements and digital twins

Measurements were performed with a rotating-compensator spectroscopic ellipsometer (M-2000DI, J.A. Woollam). The number of angles of incidence (AoIs) was one (65°), five (50–70°) or nine (45–85°), and the integration time per AoI was 1, 5 or 30 s; the nine combinations of these settings were used as the measurement conditions. The measured spectra comprised 708 points in the range 0.73–6.46 eV and were interpolated to 100 photon energies in the range 0.75–5.95 eV for input to the deep-learning models. The first measurement of each sample was made at one AoI with an integration time of 1 s, and the integration time and number of AoIs were then adjusted based on the AI scientist's decisions. For thin-film samples, the substrate was also measured before film deposition, at nine AoIs with an integration time of 30 s, except for one sample (#118 in Fig. 5e) whose substrate was not available, for which simulated substrate spectra were used. For samples on glass substrates, translucent adhesive tape was applied to the rear surface of the substrate to suppress backside reflections[33].

The measurement cost $C$ (in seconds) of the instrument used in this study was defined, in terms of measurement time, as

$$C = N_{\mathrm{AoI}} t + 0.8(N_{\mathrm{AoI}} - 1) \tag{1}$$

where $N_{\mathrm{AoI}}$ is the number of AoIs, $t$ is the integration time per AoI (in seconds) and 0.8 s is the measured time required to move the arm once to change the AoI. The cumulative cost for a sample was the sum of the costs of all measured conditions.

Digital twins were generated for four optical models: a film with a surface roughness layer on a substrate (roughness/bulk/substrate, RBS), a film on a substrate (bulk/substrate, BS), a substrate with a surface roughness layer (roughness/substrate, RS) and a flat substrate. For isotropic materials, the optical constants of real materials[20,21] were used. For uniaxially anisotropic samples, the digital twins with in-plane anisotropy (RBS, BS, RS and flat substrate) were generated from the dielectric functions in an optical constants database[20] and in the materials library of CompleteEASE[34]. For materials with out-of-plane anisotropy (RBS and BS), because few reported data meet the requirements of this study, optical constants based on hypothetical transition peaks were used in addition to the reported optical constants[20,35]. The layer thicknesses of the RBS, BS and RS models were then set at random. Finally, the ($\psi$, $\Delta$) spectra were calculated for each optical model[8].

For each digital twin, the noise $\delta\psi(E, \theta)$ determined from actual measurements at each AoI ($\theta$) was added to the simulated spectrum $\psi_{\mathrm{sim}}(E, \theta)$, where $E$ is the photon energy, to give the pseudo-measured spectrum of the twin, $\psi_{\mathrm{twin}}(E, \theta) = \psi_{\mathrm{sim}}(E, \theta) + \delta\psi(E, \theta)$. The measurement noise was obtained by measuring the same position on the same sample twice under the same conditions[36]:

$$\delta\psi(E, \theta) = \frac{\psi_1(E,\theta) - \psi_2(E,\theta)}{\sqrt{2}} \tag{2}$$

where $\psi_1(E, \theta)$ and $\psi_2(E, \theta)$ are the spectra obtained when an arbitrary sample was measured twice under the same conditions. The noise in $\Delta$ was set to twice $\delta\psi(E, \theta)$: i.e., $\delta\Delta(E, \theta) = 2\delta\psi(E, \theta)$[12]. At photon energies where the spectrum changes steeply, however, the difference between the two measurements occasionally showed isolated spikes caused by the steep spectral variation; these points (a total of 6 data points across 243 noise spectra) were identified by visual inspection and replaced by linear interpolation between the neighboring points (Supplementary Note 1).

The measurement noise in twins was prepared by measuring samples in which thin films had been deposited on semiconductor, transparent and metal substrates, at nine AoIs and three integration times. To each calculated spectrum of a digital twin, we added noise corresponding to its substrate, AoI and integration time, selected at random from three candidates. Examples of the noise and the standard deviation of each noise spectrum are given in Supplementary Note 1.

From the generated digital twins, the experience database (eDB; 1,038,754 entries in total) was constructed. Each entry of the eDB corresponds to one 4D oracle, as shown in Fig. 2. Further details of the construction of the eDB are given in Supplementary Note 2.

## Deep-learning ellipsometry

For the analysis of the optical constants and thicknesses ($nkd$) with the RBS, BS and RS optical models, high-accuracy in-house deep-learning ellipsometry (DLE) models were used. All the DLE models, except the substrate classifier, were trained using large datasets of hypothetical dielectric functions, with the number of training samples per model on the order of $10^6$–$10^8$, and with no overlap between the training and digital-twin optical constants. The substrate classifier was trained on ellipsometry spectra calculated from the reported optical constants of real substrate materials[20].

To determine ($n$, $k$) and the thicknesses of isotropic thin films (RBS and BS models), a recently reported model[37] based on feature-wise linear modulation (FiLM)[38] was used. In this method, the ellipsometric spectra of the growth substrate, including multilayer substrates, are provided alongside those of the thin-film structure, enabling rapid characterization of thin films even on multilayer substrates. For the RS model, by contrast, a convolutional neural network model was used[12]. As a result, 18 isotropic $nkd$ models were used to evaluate isotropic samples, corresponding to the combinations of three optical models (RBS, BS and RS), two material types (S, for semiconducting and transparent materials; T, for transparent conducting oxides (TCOs)) and three numbers of AoIs.

The DLE analyses described above are strongly affected by spectral noise, and the spectra were therefore denoised with our in-house deep-learning models[39]. For the classification of the optical model (RBS, BS, RS or flat substrate), a model newly trained after changing the inputs and outputs of a reported model[40] was used. For the classification of the thin-film material (amorphous, crystalline, organic, TCO or transparent material), a model extended from the reported model[40] was used. In addition, because the fitting agent needs to identify the substrate before film deposition when it performs a fitting analysis, a substrate classifier that distinguishes 24 classes was developed.

For the analysis of samples with out-of-plane or in-plane uniaxial anisotropy, new analysis methods based on a two-layer bidirectional long short-term memory (BiLSTM) network[41,42] were established. For out-of-plane anisotropy, four models, corresponding to the combinations of two film structures (RBS and BS) and two substrates ($SiO_2$ (2 nm)/Si and glass), were used for nine-AoI measurements. These models treat the $NCS$ ellipsometry spectra at the nine AoIs as a sequence along the photon-energy axis, and output the thicknesses and the ordinary and extraordinary optical constants ($n_o$, $k_o$, $n_e$, $k_e$). Here, $N$, $C$ and $S$ are given by the following equation.

$$N = \cos 2\psi, \quad C = \sin 2\psi \cos \Delta, \quad S = \sin 2\psi \sin \Delta \tag{3}$$

For in-plane anisotropy, by contrast, one optical-model classifier and three $nkd$ models (RBS, BS and RS) that take the ($\psi$, $\Delta$) spectra at two rotation azimuths and nine AoIs as inputs were used. Further details of all the models described above and the architectures of the DLE networks are given in Supplementary Note 5.

## Construction of the 4D oracle and definition of success and stopping criteria

For each digital twin, we constructed a 4D oracle that records the verdict (success or failure) for each analysis candidate (Fig. 2). For the isotropic and out-of-plane anisotropic twins in the eDB, the success or failure of all 108 candidates of the isotropic analysis was determined, whereas the out-of-plane anisotropic analysis was performed only for the nine-AoI measurement conditions (integration time: 1 s for isotropic twins; 1, 5 and 30 s for out-of-plane anisotropic twins). As this anisotropic analysis yields eight candidates per measurement condition, each 4D oracle holds 116 verdicts for an isotropic twin (108 + 8) and 132 for an out-of-plane anisotropic twin (108 + 8 × 3; Supplementary Note 2). The optical-model classification probabilities were recorded for all digital twins. For digital twins whose true optical model was a flat substrate, the success or failure of answering “flat substrate” was additionally recorded under each measurement condition.

The 4D oracle was obtained by the following procedure. First, for each digital twin and each measurement condition, 11 ellipsometry spectra were generated with the number of denoising passes $j$ = 0–10 ($j = 0$ corresponds to raw ellipsometry spectra), and each of them was analysed with six DLE models, namely the combinations of the three optical models (RBS, BS and RS) and the two material-specific networks (S and T). Next, the spectra were recalculated from each result and compared with the spectra before denoising using

$$NCS^{\mathrm{RMSE}(j)} = \sqrt{\frac{1}{N_{\mathrm{AoI}}L}\sum_{i=1}^{N_{\mathrm{AoI}}}\sum_{n=1}^{L}\left[\left(N_{i,n}^{\mathrm{recal}(j)} - N_{i,n}^{0}\right)^2 + \left(C_{i,n}^{\mathrm{recal}(j)} - C_{i,n}^{0}\right)^2 + \left(S_{i,n}^{\mathrm{recal}(j)} - S_{i,n}^{0}\right)^2\right]} \tag{4}$$

where $N_{\mathrm{AoI}}$ is the number of AoIs, $L$ is the number of energy points, $N^{\mathrm{recal}(j)}$, $C^{\mathrm{recal}(j)}$ and $S^{\mathrm{recal}(j)}$ are the values recalculated from the results obtained with $j$ denoising passes, and $N^0$, $C^0$ and $S^0$ are the measured values. For each of the six analyses, the number of denoising passes $j$ that minimized $NCS^{\mathrm{RMSE}(j)}$ was selected. With the $(n, k)$ obtained for this $j$ fixed, a nonlinear regression analysis was then performed in which only $d_{\mathrm{b}}$ and/or $d_{\mathrm{s}}$ were free parameters. This fitting analysis was performed for both the DLE analyses assuming semiconducting and transparent materials (S) and TCOs (T); the resulting routes are denoted by S+fit and T+fit, respectively. As a result, 12 analysis candidates, corresponding to three optical models and four analysis routes, were obtained for each measurement condition. For out-of-plane anisotropic characterization, eight further candidates were added from the four *nkd* models and their thickness fits.

Finally, to allow comparison with the fitting errors of manual analyses performed with commercial software (CompleteEASE, J.A. Woollam)[43], the mean squared error (MSE) of each analysis candidate of the 4D oracle was calculated as

$$\mathrm{MSE} = \sqrt{\frac{1}{3N_{\mathrm{AoI}}L - m}\sum_{i=1}^{N_{\mathrm{AoI}}}\sum_{n=1}^{L}\left[\left(\frac{N_{i,n}^{\mathrm{recal}} - N_{i,n}^{0}}{\delta}\right)^2 + \left(\frac{C_{i,n}^{\mathrm{recal}} - C_{i,n}^{0}}{\delta}\right)^2 + \left(\frac{S_{i,n}^{\mathrm{recal}} - S_{i,n}^{0}}{\delta}\right)^2\right]} \tag{5}$$

where $N^{\mathrm{recal}}$, $C^{\mathrm{recal}}$ and $S^{\mathrm{recal}}$ are the values recalculated for the analysis candidate, $m$ is the number of fitted parameters and $\delta$ is the assumed measurement error of $N$, $C$ and $S$. As in the software, $\delta$ was fixed at 0.001 irrespective of the measurement condition so that MSE ~ 1 corresponds to agreement with this error. The anisotropic-to-isotropic MSE ratio, $\mathrm{MSE}_{\mathrm{aniso}}/\mathrm{MSE}_{\mathrm{iso}}$, was defined as the minimum MSE of the out-of-plane anisotropic candidates ($\mathrm{MSE}_{\mathrm{aniso}}$) divided by the minimum MSE of the isotropic candidates ($\mathrm{MSE}_{\mathrm{iso}}$) at nine AoIs (see Supplementary Note 2 for details).

Each oracle verdict was judged with the following success criteria; the selected optical model must agree with the correct optical model, and the numerical criteria $n^{\mathrm{MAE}} \leq 0.08$, $k^{\mathrm{MAE}} \leq 0.04$, $d_{\mathrm{s}}^{\mathrm{err}} \leq 2$ nm and $d_{\mathrm{b}}^{\mathrm{err}} \leq 5\%$ must be satisfied (the ground-truth criteria). Here, the errors in the optical constants and thicknesses were evaluated using the true values of the digital twin ($n^{\mathrm{true}}$, $k^{\mathrm{true}}$, $d_{\mathrm{s}}^{\mathrm{true}}$ and $d_{\mathrm{b}}^{\mathrm{true}}$) as $d_{\mathrm{s}}^{\mathrm{err}} = |d_{\mathrm{s}} - d_{\mathrm{s}}^{\mathrm{true}}|$, $d_{\mathrm{b}}^{\mathrm{err}} = |d_{\mathrm{b}} - d_{\mathrm{b}}^{\mathrm{true}}| / d_{\mathrm{b}}^{\mathrm{true}}$ and

$$\xi^{\text{MAE}} = \frac{1}{L} \sum_{l=1}^{L} \left| \xi_l - \xi_l^{\text{true}} \right| \tag{6}$$

where $\xi$ denotes $n$ or $k$.

Moreover, the stopping criteria of the decision agent, given below, were incorporated into the success criteria for each analysis candidate; a candidate was judged a success only when it satisfied both the ground-truth criteria above and the stopping criteria of the decision agent (Supplementary Table 2). The stopping criteria of the decision agent require all of the following: $NCS^{\text{RMSE}} \leq 0.05$, $\psi^{\text{MAE}} \leq 0.5°$, $\Delta^{\text{MAE}} \leq 2.5°$, $n > 0$, $k \geq 0$, $d_{\text{b}} \geq 0$ and $d_{\text{s}} \geq 0$. Here, $\psi^{\text{MAE}}$ and $\Delta^{\text{MAE}}$ are the mean absolute errors of $\psi$ and $\Delta$, defined as

$$\zeta^{\text{MAE}} = \frac{1}{N_{\text{AoI}} L} \sum_{i=1}^{N_{\text{AoI}}} \sum_{n=1}^{L} \left| \zeta_{i,n}^{\text{recal}} - \zeta_{i,n}^{0} \right| \tag{7}$$

where $\zeta$ denotes $\psi$ or $\Delta$, and the superscripts recal and 0 denote the recalculated and measured values, respectively. For flat substrates, $(n, k)$ were directly obtained from the pseudo-dielectric function at 65°, yielding zero recalculation error at this angle in principle. Thus, the stopping criteria were deemed satisfied for single-AoI measurements and evaluated only at the remaining AoIs for multi-AoI measurements.

## Retrieval of experience

Analogous twins were retrieved from the eDB with a retrieval vector consisting of 186 features. As shown in Fig. 2b, the 186-dimensional retrieval vector obtained from the analysis is divided into four groups: (a) $NCS^{\text{RMSE}}$ in each of ten intervals of ten points into which the 100 energy points were divided (120 features); (b) $NCS^{\text{RMSE}}$, $\psi^{\text{MAE}}$ and $\Delta^{\text{MAE}}$ over the whole spectrum (36 features); (c) $d_{\text{s}}$ and $d_{\text{b}}$ (24 features); and (d) the optical-model classification probabilities selected for the six DLE analyses (6 features). After the common logarithm was taken for groups (a) and (b), each feature $x_f$ was standardized as

$$z_f = \frac{x_f - \mu_f}{(\sigma_f + \eta)\sqrt{4m_g}} \tag{8}$$

where $\mu_f$ and $\sigma_f$ are the mean and standard deviation of feature $f$ over the isotropic 4D oracles under the same measurement condition, and $m_g$ is the number of features in the group $g$ to which $x_f$ belongs ($m_g = 120$ for the interval $NCS^{\text{RMSE}}$, 36 for the whole spectrum errors, 24 for the layer thicknesses and 6 for the classification probabilities), so that the four groups contribute to the distance with equal weight. The constant $\eta = 10^{-6}$ in equation (8) prevents division by zero for features with $\sigma_f = 0$. Finally, from the $z_f$ thus obtained, the distance to the $u$th 4D oracle in the eDB was calculated as

$$D_u = \sqrt{\sum_{f=1}^{186} \left( z_f - z_{u,f} \right)^2} \tag{9}$$

where $z_{u,f}$ is the corresponding feature value for the $u$th 4D oracle. The 20 entries with the smallest $D_u$ were then extracted as analogous twins. After a re-measurement, the distances obtained under all the conditions measured so far were combined for each twin as their root mean square. The decision agent was also given the distance to each analogous twin and a distance ratio indicating whether sufficiently similar twins existed in the eDB (Supplementary Note 6). The out-of-plane anisotropic 4D oracles were standardized in the same way so that they could also be retrieved.

## LLM agents

The decision agent and the fitting agent used Claude Fable 5.2 (Anthropic; accessed through the API with effort set to xhigh) to make advanced scientific decisions. The report agent used Qwen3.8-Flash-Next (Qwen Team, Alibaba

Group), which was run on a local server, to write the text of the reports. The report agent had access to the text of two reference books on spectroscopic ellipsometry[18,20], which it could search and read to supplement its domain knowledge (Supplementary Note 9). This access proved critical, markedly improving the quality of the physical reasoning in the reports. The other settings of the LLMs are given in Supplementary Note 4.

The decision agent received the analysis results for the sample and the analysis outcomes of the 20 analogous twins (Supplementary Tables 7 and 8), together with the history of its previous decisions and the cumulative cost. The analysis results for the sample comprised the features used to construct the 186-dimensional retrieval vector and auxiliary quantities derived from the same analyses; the complete input is specified in Supplementary Notes 3 and 6. For each analogous twin, the agent received the anisotropic-to-isotropic MSE ratio ($\mathrm{MSE}_{\mathrm{aniso}}/\mathrm{MSE}_{\mathrm{iso}}$) recorded in its 4D oracle at nine AoIs and 1 s. The agent also received this ratio for the analysing sample; each time the sample was measured at nine AoIs, minimum MSE values and their ratio were updated and provided to the agent.

The agent then selected one of the following four actions. (i) Re-measure: measure again with a specified number of AoIs and integration time, and repeat the generation of the analysis candidates and the retrieval of 4D oracles. (ii) Re-analyse: measure at nine AoIs if necessary and add the eight analysis candidates for out-of-plane anisotropy. (iii) Finish A: adopt a candidate that satisfies the stopping criteria (when the agent judges that neither a film nor a roughness layer is present, the flat-substrate optical model is adopted). (iv) Finish B: adopt the best candidate even if it does not satisfy the stopping criteria. The objective of Finish B is to avoid unnecessary increases in the cumulative measurement cost. The number of decisions made by the decision agent is limited to nine (Supplementary Note 6).

Next, the fitting agent, keeping the optical model of the adopted candidate fixed, selected one of three actions at each step: fit (FIT), removal of oscillators (DROP) or adoption (ADOPT). For isotropic films (RBS and BS), this agent was given the ($n$, $k$) of the adopted candidate from the DLE analysis, the classification probabilities of the thin-film classifier, and the ground-truth ($n$, $k$) of the 20 analogous twins with corresponding material names. In the FIT action, the fitting agent selected one of the dielectric function models (Cauchy[8], Tauc–Lorentz[14], Drude + Tauc–Lorentz[15] or B-spline[44]) and executed the fit. After each fit, it received the recalculation errors, ($n$, $k$), the thicknesses, and the fitted parameter values with their 90% confidence intervals and selected the next action. When the B-spline model was specified, the result of that fit was converted to the Cauchy, Tauc–Lorentz or Drude + Tauc–Lorentz model specified by the fitting agent, and all parameters and the thicknesses were fitted again; this was done to suppress the ripple artefacts that tend to arise with B-splines. For samples with out-of-plane anisotropy, only FIT with the B-spline model and ADOPT were available, and either the DLE prediction or the B-spline result could be adopted directly. In the DROP action, the agent selected the oscillators that it judged unnecessary in the fitted model, and the fit was repeated without them (several oscillators could be removed at once). In the ADOPT action, the fitting agent compared the various results obtained from the fitting analyses with the result estimated by the DLE model and selected the more plausible result as the final result. The automated fitting procedure is described in Supplementary Note 8.

Finally, the report agent determined a confidence rank (A–E) for the analysis from the MSE and the relative uncertainties of the thicknesses. Details of the report generation are summarized in Supplementary Note 9. The full system prompts of the three agents are provided as English translations in Supplementary Note 3 and as the original Japanese text in Supplementary Data 1.

## Evaluation

In the analyses of unseen isotropic and out-of-plane anisotropic twins (Fig. 4), an analysis was regarded as correct when the final analysis candidate (before fitting by the fitting agent) satisfied the success criteria. To keep the test twins unseen, 21,784 twins were excluded from retrieval, leaving 1,016,970 entries (Supplementary Note 6). In the digital-twin analyses, the AI scientist performed each analysis without knowing the ground truth of the twin; only after the results had been fully obtained were they compared with the ground truth to calculate the success rate.

In Phase 4, real samples were analysed by the AI scientist in a fully closed loop using the entire eDB of 1,038,754 entries. The sample set consisted of 118 device-grade samples prepared by various fabrication methods (110 isotropic, five with out-of-plane anisotropy and three with in-plane anisotropy). Samples that could be analysed by either the AI scientist or a human analyst were used, and samples that neither could analyse were excluded as unanalysable samples. Details of each sample and analysis results are given in Supplementary Note 10. The digital twins and real samples with in-plane anisotropy were evaluated with a ‘fixed flow’, in which the analysis procedure is fixed and no LLM is used (Supplementary Note 7).

The pass rate was the fraction of real-sample analyses judged to pass by experienced human assessors. The analysis results obtained by the AI scientist and by a human analyst were placed side by side without revealing which was which, and the assessors judged each result individually as a pass or a fail based on the analysis results (i.e., the optical-constant spectra of the sample, the sample structure, the fit to the ellipsometry spectra, its MSE and the estimated bandgap $E_g$). In this assessment, a result in which $k$ showed a small tail in the region below $E_g$ (caused by an improper modelling of the roughness layer[18]) was judged a fail, because $E_g$ cannot be determined properly. The human analysts, who knew the material name and its probable $E_g$, could avoid such tails. Moreover, an analysis was judged unsuccessful if the inclusion of an unnecessary additional peak distorted the dielectric function even slightly. Misclassification of an isotropic sample as anisotropic was also considered a failure, even when the estimated $n$ and $k$ spectra were approximately correct. These examples are summarized in Supplementary Note 11. When the results of the AI scientist and the human analyst differed slightly but it could not be determined which was incorrect, both were judged as passes. In one analysis of a real film with in-plane anisotropy (#118 in Fig. 5e), the AI scientist correctly determined the optical dispersions but interchanged the ordinary and extraordinary optical constants, and its analysis was judged a fail; the expert, who knew the direction of the optic axis, assigned them correctly and passed.

To compare the AI scientist and human experts on the same basis, the MSEs in Fig. 5 were recalculated from identical measured spectra (nine AoIs, 30 s; both principal-axis azimuths for samples with in-plane anisotropy) using equation (5) with $m = 0$, $L = 100$ and $N_{\mathrm{AoI}} = 9$.

## Fitting analysis by the fitting agent

In the fitting analysis performed by the fitting agent, the initial values of the dielectric function model selected by the agent were first calculated from the $(n, k)$ estimated by the DLE model. For the Tauc–Lorentz model, the onset of $\varepsilon_2$ was taken as $E_g$ of the first oscillator, and the parameters of this oscillator were first fitted to $\varepsilon_2$ while the fitting range was extended towards higher energies[20,45]. Next, one more oscillator was added in the higher-energy region where a discrepancy from $\varepsilon_2$ remained, and its parameters were adjusted to improve the agreement at higher energies. This procedure was repeated, and finally all parameters were adjusted simultaneously to minimize the difference from $(n, k)$. For models containing a Drude term, the parameters of the Drude term were first determined from the shapes of the $\varepsilon_1$ and $\varepsilon_2$ spectra on the low-energy side[15], and the remaining absorption was represented by Tauc–Lorentz oscillators in the same way. The number of Tauc–Lorentz peaks was limited to 12 or fewer for the Tauc–Lorentz model and to one to five for the Drude + Tauc–Lorentz model. For the Cauchy model, the coefficients $A$, $B$ and $C$ were determined directly by fitting to $n$ only. For the B-spline model, $\varepsilon_2$ was expressed as a sum of B-spline functions and $\varepsilon_1$ was expressed with the same coefficients through the Kramers–Kronig relations; the coefficients that reproduce both $\varepsilon_1$ and $\varepsilon_2$ were then determined directly by least-squares fitting[12]. The initial thickness values were based on estimates from the DLE model. Starting from these initial values, the thicknesses and all parameters were then fitted to the measured spectra to minimize MSE.

## Manual analysis by human analysts

The same samples were also analysed manually by three groups with different levels of experience in ellipsometry analysis (experts, intermediate analysts and novices; three analysts in each group); within each group, the samples were divided among the three analysts. As a rough guide, the analysis experience of the groups was about one year (experts), one month (intermediate analysts) and one week (novices). The analysts used the data measured at nine AoIs with an integration time of 30 s and the commercial analysis software (CompleteEASE)[34]. All human analysts were informed of the film and substrate materials, the basic layer structure and whether each sample was optically anisotropic. They were not told whether a surface roughness layer was present. Each analyst was free to choose the AoIs used for fitting. The analysis time was limited to 1 h per sample and analyses that were not completed within 1 h were judged as fails.

For isotropic film samples in which a non-absorbing low-energy region existed, the experts first represented the film with the Cauchy model to determine the layer thicknesses, and then analysed the data using the B-spline model or the Tauc–Lorentz model. For films with Drude absorption, the parameters of the Drude term and the layer thicknesses were fitted first, and the Tauc–Lorentz model was then added. For samples with out-of-plane anisotropy, initial values were first obtained by assuming an isotropic film, after which the analysis was switched to an anisotropic one using the Tauc–Lorentz or B-spline model. To maintain consistency, multi-sample analysis[43] was not performed for out-of-plane anisotropic samples. For samples with in-plane anisotropy, the data measured at the two principal-axis azimuths were used; after initial values had been obtained, the optical constants along each axis were determined[8].

The experts were not only thoroughly familiar with the operation of the analysis software but also had sufficient knowledge of the bandgaps of the materials and of the typical shapes of their dielectric functions. Drawing on this experience-based knowledge, they were able to select appropriate models from the measured ellipsometry spectra and to change the number of AoIs used in the analysis and the analysis procedure flexibly. When a fit failed, they were also able to infer the cause from error messages, correlations between parameters and the validity of the initial values, and to recover the analysis. The novices, by contrast, had basic knowledge of the software and dielectric function models, but their knowledge and experience with material-specific dielectric-function shapes, appropriate analysis procedures, and how to handle failed fits were limited. In particular, they had difficulty judging the physical validity of the dielectric functions obtained and tended to produce physically unnatural dielectric functions, for example, by introducing an excessive number of oscillators to reduce the MSE. The intermediate analysts lay between the experts and the novices in knowledge and analytical ability: they could carry out the standard analysis procedure for isotropic films, but their knowledge of material-specific dielectric-function shapes and their ability to handle failed fits were limited compared with those of the experts.

# References

1. Kaduk, J. A. et al. Powder diffraction. *Nat. Rev. Methods Primers* **1**, 77 (2021).

2. Szymanski, N. J. et al. Adaptively driven X-ray diffraction guided by machine learning for autonomous phase identification. *npj Comput. Mater.* **9**, 31 (2023).

3. Yu, D., Zhu, Z., Leng, F. & Zhu, Y. Equivariant diffusion solution for inorganic crystal structure determination from powder X-ray diffraction data. *Nat. Commun.* **17**, 3274 (2026).

4. Lu, C. et al. Towards end-to-end automation of AI research. *Nature* **651**, 914–919 (2026).

5. Chen, Z. et al. An agentic artificially intelligent X-ray scientist. *Nat. Mach. Intell.* **8**, 1075–1086 (2026).

6. Mandal, I. et al. Evaluating large language model agents for automation of atomic force microscopy. *Nat. Commun.* **16**, 9104 (2025).

7. Szymanski, N. J. et al. An autonomous laboratory for the accelerated synthesis of inorganic materials. *Nature* **624**, 86–91 (2023); author correction **650**, E1 (2026).

8. Fujiwara, H. *Spectroscopic Ellipsometry: Principles and Applications* (Wiley, 2007).

9. Hilfiker, J. N. et al. Survey of methods to characterize thin absorbing films with spectroscopic ellipsometry. *Thin Solid Films* **516**, 7979–7989 (2008).

10. Liu, J., Zhang, D., Yu, D., Ren, M. & Xu, J. Machine learning powered ellipsometry. *Light Sci. Appl.* **10**, 55 (2021).

11. Li, Y., Wu, Y., Yu, H., Takeuchi, I. & Jaramillo, R. Deep learning for rapid analysis of spectroscopic ellipsometry data. *Adv. Photonics Res.* **2**, 2100147 (2021).

12. Oka, R. et al. Deep learning ellipsometry: ultrafast and high-accuracy determination of optical constants, film structures, and bandgaps. *Mater. Today Commun.* **48**, 113448 (2025).

13. Stanovich, K. E. & West, R. F. Individual differences in reasoning: implications for the rationality debate? *Behav. Brain Sci.* **23**, 645–665 (2000).

14. Jellison, G. E. Jr & Modine, F. A. Parameterization of the optical functions of amorphous materials in the interband region. *Appl. Phys. Lett.* **69**, 371–373 (1996); Erratum: *Appl. Phys. Lett.* **69**, 2137 (1996).

15. Fujiwara, H. & Kondo, M. Effects of carrier concentration on the dielectric function of ZnO:Ga and $In_2O_3$:Sn studied by spectroscopic ellipsometry: Analysis of free-carrier and band-edge absorption. *Phys. Rev. B* **71**, 075109 (2005).

16. Snyder, P. G., Woollam, J. A., Alterovitz, S. A. & Johs, B. Modeling $Al_xGa_{1-x}As$ optical constants as functions of composition. *J. Appl. Phys.* **68**, 5925–5926 (1990).

17. Minoura, S. et al. Optical constants of $Cu(In, Ga)Se_2$ for arbitrary Cu and Ga compositions. *J. Appl. Phys.* **117**, 195703 (2015).

18. Fujiwara, H. & Collins, R. W. (eds) *Spectroscopic Ellipsometry for Photovoltaics Vol. 1: Fundamental Principles and Solar Cell Characterization* (Springer, 2018).

19. Yokoyama, D. Molecular orientation in small-molecule organic light-emitting diodes. *J. Mater. Chem.* **21**, 19187–19202 (2011).

20. Fujiwara, H. & Collins, R. W. (eds) *Spectroscopic Ellipsometry for Photovoltaics: Vol. 2: Applications and Optical Data of Solar Cell Materials* (Springer, 2018).

21. Nishigaki, Y. et al. Extraordinary strong band-edge absorption in distorted chalcogenide perovskites. *Sol. RRL* **4**, 1900555 (2020).

22. Sittinger, V., Schulze, P. S. C., Messmer, C., Pflug, A. & Goldschmidt, J. C. Complex refractive indices of Spiro-TTB and $C_{60}$ for optical analysis of perovskite silicon tandem solar cells. *Opt. Express* **30**, 37957–37970 (2022).

23. Kageyama, S., Akagawa, M. & Fujiwara, H. Dielectric function of *a*-Si:H based on local network structures. *Phys. Rev. B* **83**, 195205 (2011).

24. Koida, T. et al. Hydrogen-doped $In_2O_3$ transparent conducting oxide films prepared by solid-phase crystallization method. *J. Appl. Phys.* **107**, 033514 (2010).

25. Zablocki, J. et al. Structure and dielectric properties of anisotropic *n*-alkyl anilino squaraine thin films. *J. Phys. Chem. C* **124**, 22721–22732 (2020).

26. Jellison, G. E. Jr., Cureton, W. F. & Arteaga, O. Optical functions of uniaxial rutile and anatase ($TiO_2$) revisited. *Surf. Sci. Spectra* **31**, 026001 (2024).

27. Heyd, J., Scuseria, G. E. & Ernzerhof, M. Hybrid functionals based on a screened Coulomb potential. *J. Chem. Phys.* **118**, 8207–8215 (2003); Erratum: *J. Chem. Phys.* **124**, 219906 (2006).

28. Schmidt, D. & Schubert, M. Anisotropic Bruggeman effective medium approaches for slanted columnar thin films. *J. Appl. Phys.* **114**, 083510 (2013).

29. Hong, N., Synowicki, R. A. & Hilfiker, J. N. Mueller matrix characterization of flexible plastic substrates. *Appl. Surf. Sci.* **421**, 518–528 (2017).

30. Polyanskiy, M. N. Refractiveindex.info database of optical constants. *Sci. Data* **11**, 94 (2024).

31. Nishiwaki, M. & Fujiwara, H. Highly accurate prediction of material optical properties based on density functional theory. *Comput. Mater. Sci.* **172**, 109315 (2020).

32. Takahashi, A., Kumagai, Y., Takamatsu, A. & Oba, F. Deep learning-based extraction of promising material groups and common features from high-dimensional data: a case of optical spectra of inorganic crystals. *Adv. Intell. Discov.* e202600007 (2026).

33. Synowicki, R. A. Suppression of backside reflections from transparent substrates. *Phys. Status Solidi C* **5**, 1085–1088 (2008).

34. J.A. Woollam Co. CompleteEASE, version 6.72a (J.A. Woollam Co., Inc., Lincoln, NE, 2023).

35. Kamptner, A., Scharber, M. C. & Schiek, M. Accurate determination of the uniaxial complex refractive index and the optical band gap of polymer thin films to correlate their absorption strength and onset of absorption. *ChemPhysChem* **25**, e202400233 (2024).

36. Thompson, D. W. & Woollam, J. A. Enhancing infrared response of adsorbed biomaterials using ellipsometry and

textured surfaces. *Journal of Spectroscopy* **19**, 147–164 (2005).

37. Ikarashi, Y. et al. Breaking the fixed-substrate limitation of deep learning ellipsometry with pseudo-substrate spectra. Preprint at arXiv:2611.20694 (2026).

38. Perez, E., Strub, F., de Vries, H., Dumoulin, V. & Courville, A. FiLM: visual reasoning with a general conditioning layer. *Proc. AAAI Conf. Artif. Intell.* **32**, 3942–3951 (2018).

39. Yamamoto, Y. et al. Adaptive mixture-of-experts denoising for deep learning of optical ellipsometry spectra. *Mach. Learn.: Sci. Technol.* **7**, 045072 (2026).

40. Hayashi, M. et al. Highly accurate classification of material types from spectroscopic ellipsometry heatmap measurements using deep learning. *Appl. Phys. Lett.* **127**, 183303 (2025).

41. Hochreiter, S. & Schmidhuber, J. Long short-term memory. *Neural Comput.* **9**, 1735–1780 (1997).

42. Schuster, M. & Paliwal, K. K. Bidirectional recurrent neural networks. *IEEE Trans. Signal Process.* **45**, 2673–2681 (1997).

43. J.A. Woollam Co. *CompleteEASE Software Manual*, version 6.54 (J.A. Woollam Co., Inc., Lincoln, NE, 2020).

44. Johs, B. & Hale, J. S. Dielectric function representation by B-splines. *Phys. Status Solidi A* **205**, 715–719 (2008).

45. Maeda, S. et al. Enhancing analysis efficiency: Automation of spectroscopic ellipsometry for crystalline semiconductors and transparent conductive oxides. *Thin Solid Films* **787**, 140099 (2023).

## Data availability

The optical constants of real materials used to generate the digital twins are available from the sources cited in Methods. The digital twins were generated by the procedure described in Methods, and the resulting dataset is too large to be deposited in a public repository. The ellipsometry data of the real samples supporting the findings of this study are available from the corresponding author upon reasonable request.

## Code availability

The code for the agent framework will be deposited in Zenodo upon publication under a non-commercial academic license. The fitting module is in-house software and is not included in this release; the fitting procedure is described in Methods.

## Acknowledgements

We gratefully acknowledge Yuya Fujiwara (Leverages Co., Ltd.) for valuable advice on the design of the AI scientist. We thank Akira Terakawa (Panasonic Corporation) for providing the $In_2O_3$:Sn (ITO) and $In_2O_3$:W (IWO) films. The work at Gifu University was supported by JSPS KAKENHI Grant No. 23K03923. The work at Johannes Kepler University was supported by Linz Institute of Technology LIT-2023-12-SEE-114 SLIME. The work at Institute of Science Tokyo was supported by the Ministry of Education, Culture, Sports, Science, and Technology (MEXT) through the Element Strategy Initiative to Form Core Research Center (Grant No. JPMXP0112101001) and MEXT Program: Data Creation and Utilization Type Material Research and Development Project (Grant No. JPMXP1122683430). K.H. and H.Hi. were supported by JSPS KAKENHI (Grant Nos. JP26K22614 and JP24H00376).

## Author contributions

R.I. and Y.I. jointly designed the overall architecture of the AI scientist. R.I. conceived the 4D oracle, developed the LLM-based decision and fitting agents, established the LLM-based operation of the analysis tools, constructed the experience database, selected the computing servers and integrated them with the LLMs (API-based and local), and generated most of the data presented in the figures. Y.I. developed the core deep-learning ellipsometry (DLE) framework and its integration into the AI scientist, designed the analysis workflow of the DLE tools and contributed to the development of the decision agent. Within the DLE framework, Y.I. developed the isotropic DLE solvers and thin-film classification models for additional angles of incidence, optical models and substrates. N.K. developed the report agent and, together with A.B., implemented automated instrument control. J.N.H. provided experimental samples, contributed to research supervision and facilitated international collaborations. T.Mat. prepared semiconducting and transparent thin films. H.S. prepared silicon-based thin films. T.Ok. developed the analytical functions of the report agent, including alloy composition estimation and the identification of reference materials with similar optical constants. T.K. prepared transparent conducting oxide films. M.S. provided uniaxially anisotropic organic films and performed multiple-sample analyses. Within the DLE framework, A.B. developed the deep-learning models for anisotropic films, including the bidirectional long short-term memory (BiLSTM) networks; S.K. developed the out-of-plane anisotropic model; and K.K. and I.W. developed the convolutional neural networks (CNNs) for substrate classification and optical model classification, respectively. A.B. also established the analysis workflow for in-plane optical anisotropy. S.B. extracted noise characteristics from experimental ellipsometry data for the generation of digital twins. R.I., Y.I. and A.B. performed expert-level manual ellipsometry analyses; S.K., K.K. and I.W. performed intermediate-level analyses; and T.Ok., S.B. and T.Oh. performed novice-level analyses. J.N. and T.Mae. each prepared $Cu(In,Ga)Se_2$ thin films. J.T. assisted with the manual analyses. H.T. provided semiconducting thin films. T.N. and K.H. prepared chalcogenide perovskite samples under the supervision of H.Hi. and H.Ho. Y.I. drafted the Supplementary Information with N.K. and A.B., and R.I. and Y.I. contributed to drafting the Methods. H.F. conceived the study and the concept of acquiring scientific experience through digital twins, supervised the overall project, secured funding and wrote the manuscript.

## Competing interests

J.N.H. and J.T. are employees of J.A. Woollam Co., Inc. and J.A. Woollam Japan Co., Inc., respectively. The remaining authors declare no competing interests.

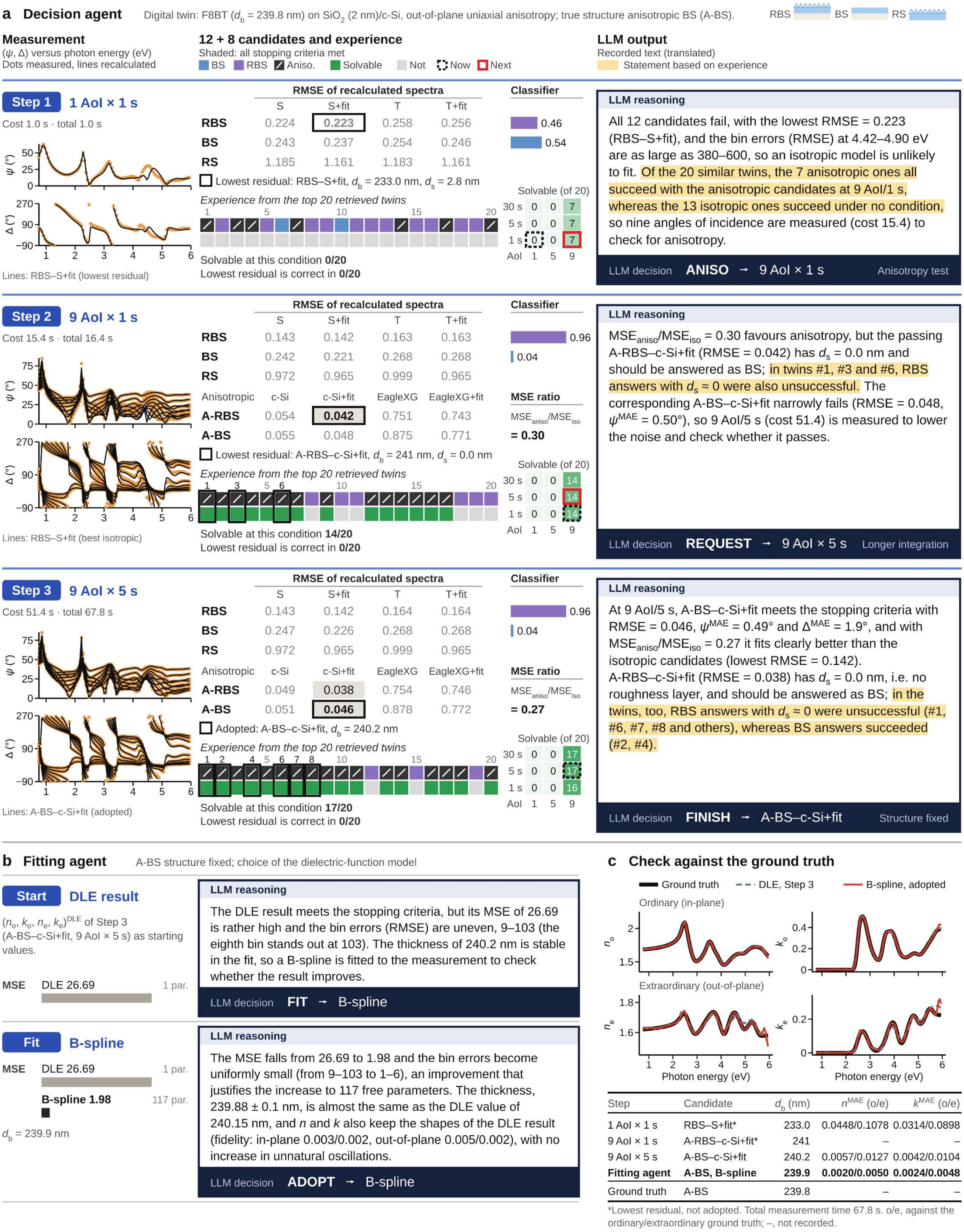

**RMSE of recalculated spectra**

| | S | S+fit | T | T+fit |
|---|---|---|---|---|
| **RBS** | 0.224 | **0.223** | 0.258 | 0.256 |
| **BS** | 0.243 | 0.237 | 0.254 | 0.246 |
| **RS** | 1.185 | 1.161 | 1.183 | 1.161 |

Solvable (of 20)

| AoI | 1 | 5 | 9 |
|---|---|---|---|
| 30 s | 0 | 0 | 7 |
| 5 s | 0 | 0 | 7 |
| 1 s | 0 | 0 | 7 |

**RMSE of recalculated spectra**

| | S | S+fit | T | T+fit |
|---|---|---|---|---|
| **RBS** | 0.143 | 0.142 | 0.163 | 0.163 |
| **BS** | 0.242 | 0.221 | 0.268 | 0.268 |
| **RS** | 0.972 | 0.965 | 0.999 | 0.965 |
| Anisotropic | c-Si | c-Si+fit | EagleXG | EagleXG+fit |
| **A-RBS** | 0.054 | **0.042** | 0.751 | 0.743 |
| **A-BS** | 0.055 | 0.048 | 0.875 | 0.771 |

Solvable (of 20)

| AoI | 1 | 5 | 9 |
|---|---|---|---|
| 30 s | 0 | 0 | 14 |
| 5 s | 0 | 0 | 14 |
| 1 s | 0 | 0 | 14 |

**RMSE of recalculated spectra**

| | S | S+fit | T | T+fit |
|---|---|---|---|---|
| **RBS** | 0.143 | 0.142 | 0.164 | 0.164 |
| **BS** | 0.247 | 0.226 | 0.268 | 0.268 |
| **RS** | 0.972 | 0.965 | 0.999 | 0.965 |
| Anisotropic | c-Si | c-Si+fit | EagleXG | EagleXG+fit |
| **A-RBS** | 0.049 | 0.038 | 0.754 | 0.746 |
| **A-BS** | 0.051 | **0.046** | 0.878 | 0.772 |

Solvable (of 20)

| AoI | 1 | 5 | 9 |
|---|---|---|---|
| 30 s | 0 | 0 | 17 |
| 5 s | 0 | 0 | 17 |
| 1 s | 0 | 0 | 16 |

| Step | Candidate | $d_b$ (nm) | $n^{MAE}$ (o/e) | $k^{MAE}$ (o/e) |
|---|---|---|---|---|
| 1 AoI × 1 s | RBS–S+fit* | 233.0 | 0.0448/0.1078 | 0.0314/0.0898 |
| 9 AoI × 1 s | A-RBS–c-Si+fit* | 241 | – | – |
| 9 AoI × 5 s | A-BS–c-Si+fit | 240.2 | 0.0057/0.0127 | 0.0042/0.0104 |
| **Fitting agent** | **A-BS, B-spline** | **239.9** | **0.0020/0.0050** | **0.0024/0.0048** |
| Ground truth | A-BS | 239.8 | – | – |

*Lowest residual, not adopted. Total measurement time 67.8 s. o/e, against the ordinary/extraordinary ground truth; –, not recorded.

**Extended Data Fig. 1 | Experience-guided autonomous characterization of an optically anisotropic organic F8BT digital twin. a**, Measurement and analysis of an F8BT film with out-of-plane uniaxial anisotropy on $SiO_2$ (2 nm)/c-Si (ground-truth bulk thickness 239.8 nm, no surface roughness). Symbols, tables, strips, grids and abbreviations are as in Fig. 3a; black frames in the strip mark the twins cited by rank in the LLM reasoning, and lines

are for the candidate named below each plot. At one angle of incidence (AoI) and a 1-s integration time, none of the 12 isotropic candidates satisfies all stopping criteria and, of the 20 analogous twins, only the 7 anisotropic ones are solvable, all at nine AoIs; the decision agent therefore requests the anisotropic analysis (ANISO) at nine AoIs and 1 s. This adds eight anisotropic candidates: anisotropic RBS and BS models (A-RBS, A-BS) from DLE networks trained for films on c-Si or EagleXG glass, with or without subsequent thickness fitting (+fit). The ratio of the minimum mean squared errors (MSEs) of the anisotropic and isotropic candidates, $\mathrm{MSE}_{\mathrm{aniso}}/\mathrm{MSE}_{\mathrm{iso}}$, is 0.30, but the only candidate meeting all stopping criteria, A-RBS–c-Si+fit, has a roughness thickness of 0.0 nm; guided by twins for which such answers failed, the agent requests a 5-s integration time and adopts A-BS–c-Si+fit. Total measurement time is 67.8 s. **b**, With A-BS fixed, the fitting agent fits a B-spline model starting from the DLE-derived optical constants. The MSE (par., free parameters) decreases from 26.69 to 1.98. **c**, Ordinary and extraordinary refractive indices ($n_{\mathrm{o}}$, $n_{\mathrm{e}}$) and extinction coefficients ($k_{\mathrm{o}}$, $k_{\mathrm{e}}$) compared with ground truth. The adopted fit gives a bulk thickness of 239.9 nm and mean absolute errors (ordinary/extraordinary) of 0.0020/0.0050 for $n$ and 0.0024/0.0048 for $k$. In **a** and **b**, LLM outputs are translated from Japanese, with selected passages edited for readability; yellow highlighting indicates LLM statements based on experience retrieved from the eDB.

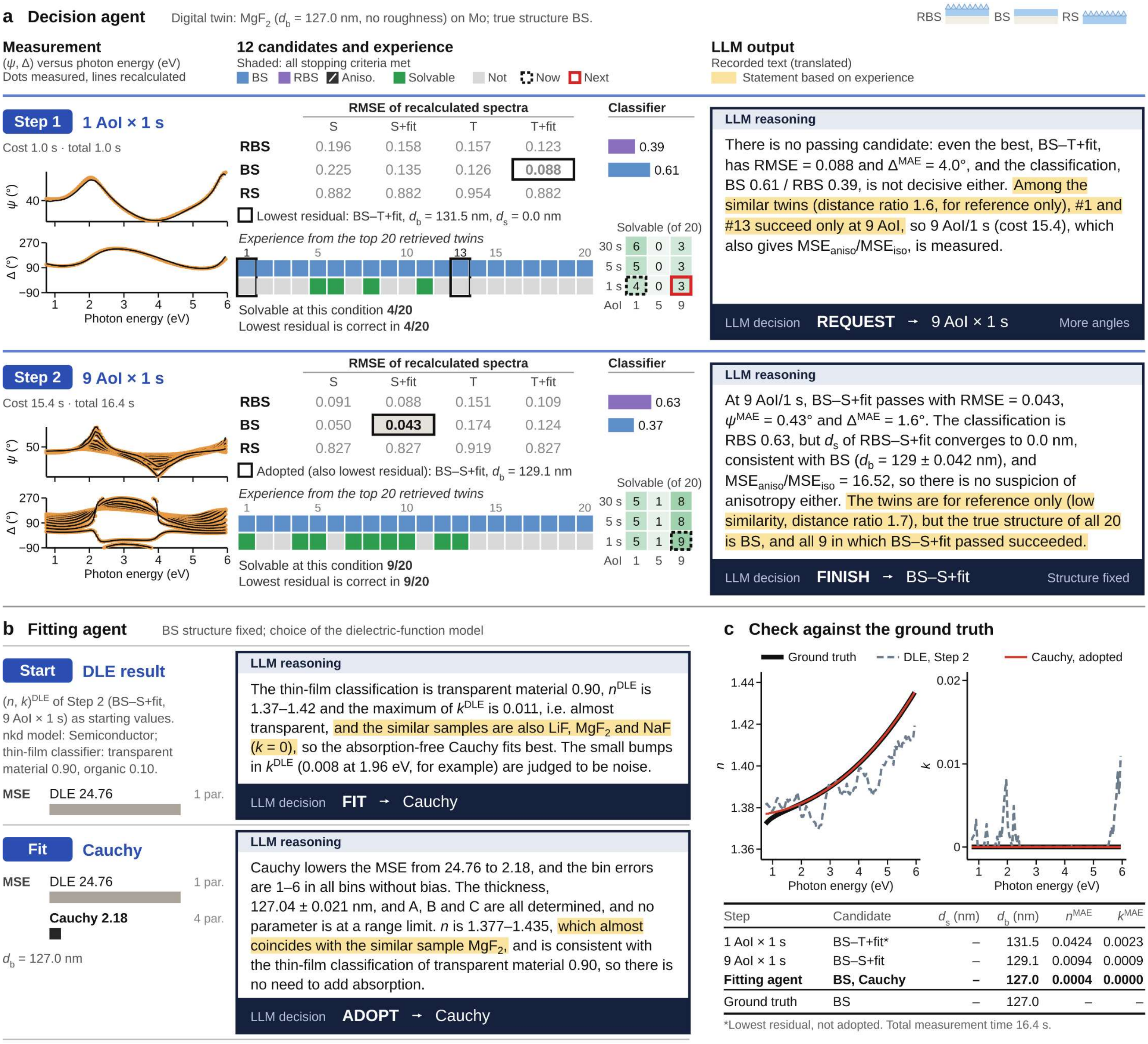

**RMSE of recalculated spectra**

| | S | S+fit | T | T+fit |
|---|---|---|---|---|
| **RBS** | 0.196 | 0.158 | 0.157 | 0.123 |
| **BS** | 0.225 | 0.135 | 0.126 | **0.088** |
| **RS** | 0.882 | 0.882 | 0.954 | 0.882 |

Solvable (of 20)

| AoI | 1 | 5 | 9 |
|---|---|---|---|
| 30 s | 6 | 0 | 3 |
| 5 s | 5 | 0 | 3 |
| 1 s | 4 | 0 | 3 |

**RMSE of recalculated spectra**

| | S | S+fit | T | T+fit |
|---|---|---|---|---|
| **RBS** | 0.091 | 0.088 | 0.151 | 0.109 |
| **BS** | 0.050 | **0.043** | 0.174 | 0.124 |
| **RS** | 0.827 | 0.827 | 0.919 | 0.827 |

Solvable (of 20)

| AoI | 1 | 5 | 9 |
|---|---|---|---|
| 30 s | 5 | 1 | 8 |
| 5 s | 5 | 1 | 8 |
| 1 s | 5 | 1 | 9 |

| Step | Candidate | $d_s$ (nm) | $d_b$ (nm) | $n^{MAE}$ | $k^{MAE}$ |
|---|---|---|---|---|---|
| 1 AoI × 1 s | BS–T+fit* | – | 131.5 | 0.0424 | 0.0023 |
| 9 AoI × 1 s | BS–S+fit | – | 129.1 | 0.0094 | 0.0009 |
| **Fitting agent** | **BS, Cauchy** | **–** | **127.0** | **0.0004** | **0.0000** |
| Ground truth | BS | – | 127.0 | – | – |

*Lowest residual, not adopted. Total measurement time 16.4 s.

**Extended Data Fig. 2 | Experience-guided autonomous characterization of an $MgF_2$ digital twin.** **a**, Measurement and analysis of an $MgF_2$ film on Mo, with a ground-truth bulk thickness of 127.0 nm and no surface roughness. Symbols, tables, strips, grids and abbreviations are as in Fig. 3a. Black frames in the strip mark the twins cited by rank in the LLM reasoning. The distance ratio is the largest distance to the 20 analogous twins normalized by its median over 150 randomly selected isotropic twins (see Methods and Supplementary Note 6). At one angle of incidence (AoI) and a 1-s integration time, no candidate satisfies all stopping criteria. Guided by the analogous twins, the decision agent requests nine AoIs at 1 s and adopts BS–S+fit despite the classifier favoring RBS. Total measurement time is 16.4 s. **b**, With BS fixed, the fitting agent uses DLE-derived optical constants and retrieved experience to select a Cauchy dielectric-function model. The mean squared error (MSE; par., free parameters) decreases from 24.76 to 2.18. **c**, Refractive index $n$, extinction coefficient $k$ and layer thickness compared with ground truth. The adopted fit gives a bulk thickness of 127.0 nm and mean absolute errors of 0.0004 and 0.0000 for $n$ and $k$, respectively. In **a** and **b**, large language model (LLM) outputs are translated from Japanese, with selected passages edited for readability; yellow highlighting indicates LLM statements based on experience retrieved from the eDB.

**Extended Data Table 1 | Measurement efficiency of the methods in Fig. 4b,c.** Results of $n = 611$ isotropic digital twins, obtained without the fitting agent. The measurement cost of sample $i$ is $C_i$ and its ideal cost $C_i^*$ is the cost of the oracle. With $S$, the set of successful samples, and $n = 611$: (1) success rate = $|S|/n$; (2) overall efficiency = $\sum_{i \in S} C_i^* / \sum_{i=1}^{n} C_i$, which equals 1 only when every sample is solved at its ideal cost and is lowered both by failures and by measurements beyond the ideal condition; (3) mean regret = $(1/|S|) \sum_{i \in S} (C_i - C_i^*)$; (4) cost per success = $\sum_{i=1}^{n} C_i / |S|$. Methods: eDB only (top-1): the 20 nearest eDB twins are retrieved at 1 AoI × 1 s and only the nearest is followed; eDB only (top-20): the lowest-cost measurement condition supported by a majority of the 20 analogous twins is selected. If no condition received majority support, the condition with the highest number of successful analyses is selected. eDB only (1 AoI × 1 s) and (9 AoI × 30 s): only the stated condition is measured, and the candidate is selected using the 20 analogous twins without an LLM. Fixed condition, no eDB: only that condition is measured and the candidate is answered. Fixed ladder, no eDB: 1 AoI × 1 s → 5 AoI × 1 s → 9 AoI × 1 s → 9 AoI × 5 s → 9 AoI × 30 s are measured in turn until the candidate of lowest $NCS^{\mathrm{RMSE}}$ meets the stopping criteria.

| Method | Successes | Success rate (%) | Overall efficiency | Mean regret (s) | Cost per success (s) |
|---|---:|---:|---:|---:|---:|
| | $\lvert S \rvert$ | $100 \lvert S \rvert / n$ | $\sum_{i \in S} C_i^* / \sum_i C_i$ | $\sum_{i \in S} (C_i - C_i^*) / \lvert S \rvert$ | $\sum_i C_i / \lvert S \rvert$ |
| Claude Fable 5.2 + eDB (1,016,970 twins) | 597 / 611 | 97.7 | 0.58 | 2.0 | 5.2 |
| Claude Fable 5.2 + eDB (40,694 twins) | 582 / 611 | 95.3 | 0.48 | 2.2 | 6.1 |
| Claude Fable 5.2 + eDB (1,000 twins) | 567 / 611 | 92.8 | 0.35 | 3.7 | 8.1 |
| Claude Fable 5.2 + eDB (100 twins) | 570 / 611 | 93.3 | 0.28 | 5.8 | 10.6 |
| Claude Fable 5.2 + eDB (10 twins) | 560 / 611 | 91.7 | 0.28 | 4.9 | 9.9 |
| Claude Fable 5.2 only | 565 / 611 | 92.5 | 0.25 | 5.9 | 11.4 |
| Qwen3.8-Flash-Next + eDB (1,016,970 twins) | 590 / 611 | 96.6 | 0.40 | 3.7 | 7.5 |
| Qwen3.8-Flash-Next + eDB (40,694 twins) | 569 / 611 | 93.1 | 0.28 | 4.1 | 9.9 |
| Qwen3.8-Flash-Next + eDB (1,000 twins) | 562 / 611 | 92.0 | 0.26 | 5.7 | 10.7 |
| Qwen3.8-Flash-Next + eDB (100 twins) | 556 / 611 | 91.0 | 0.20 | 7.6 | 14.2 |
| Qwen3.8-Flash-Next + eDB (10 twins) | 558 / 611 | 91.3 | 0.22 | 6.8 | 12.5 |
| Qwen3.8-Flash-Next only | 541 / 611 | 88.5 | 0.19 | 8.7 | 14.5 |
| Qwen3.8-27B + eDB (1,016,970 twins) | 586 / 611 | 95.9 | 0.40 | 3.4 | 7.4 |
| Qwen3.5-9B + eDB (1,016,970 twins) | 528 / 611 | 86.4 | 0.16 | 10.9 | 19.8 |
| LFM3-1.7B + eDB (1,016,970 twins) | 419 / 611 | 68.6 | 0.03 | 48.1 | 79.0 |
| eDB only (top-1) | 525 / 611 | 85.9 | 0.43 | 1.1 | 4.9 |
| eDB only (top-20) | 535 / 611 | 87.6 | 0.30 | 2.0 | 7.8 |
| eDB only (1 AoI × 1 s) | 456 / 611 | 74.6 | 0.75 | 0.0 | 1.3 |
| eDB only (9 AoI × 30 s) | 567 / 611 | 92.8 | 0.01 | 272.8 | 297.8 |
| Fixed ladder, no eDB | 396 / 611 | 64.8 | 0.32 | 0.8 | 8.2 |
| Fixed 1 AoI × 1 s, no eDB | 340 / 611 | 55.6 | 0.56 | 0.0 | 1.8 |
| Fixed 1 AoI × 5 s, no eDB | 324 / 611 | 53.0 | 0.12 | 3.9 | 9.4 |
| Fixed 1 AoI × 30 s, no eDB | 326 / 611 | 53.4 | 0.02 | 28.7 | 56.2 |
| Fixed 5 AoI × 1 s, no eDB | 389 / 611 | 63.7 | 0.16 | 6.1 | 12.9 |
| Fixed 5 AoI × 5 s, no eDB | 391 / 611 | 64.0 | 0.05 | 26.0 | 44.1 |
| Fixed 5 AoI × 30 s, no eDB | 377 / 611 | 61.7 | 0.01 | 150.9 | 248.3 |
| Fixed 9 AoI × 1 s, no eDB | 427 / 611 | 69.9 | 0.11 | 12.9 | 22.0 |
| Fixed 9 AoI × 5 s, no eDB | 417 / 611 | 68.2 | 0.04 | 48.5 | 75.3 |
| Fixed 9 AoI × 30 s, no eDB | 409 / 611 | 66.9 | 0.01 | 272.7 | 412.9 |